\pdfoutput=1
\documentclass[11pt]{article}
\usepackage[margin=1in]{geometry}
\usepackage{newtxtext,newtxmath}
\usepackage{iftex}\ifPDFTeX\input{glyphtounicode}\pdfgentounicode=1\fi
\usepackage{booktabs,graphicx,amsmath,threeparttable,caption,setspace,xcolor,placeins}
\usepackage[authoryear,round]{natbib}
\usepackage[colorlinks=true,linkcolor=blue!50!black,citecolor=blue!50!black,urlcolor=blue!50!black]{hyperref}
\hypersetup{pdftitle={Entering the Index: Do AI Benchmark Scores Respond to a Leading Leaderboard?},pdfauthor={Yukun Zhang, Qiqi Xu}}


\newcommand{\sym}[1]{\ensuremath{^{#1}}}

\title{Entering the Index:\\Do AI Benchmark Scores Respond to a Leading Leaderboard?}
\author{%
Yukun Zhang\\
{\small The Chinese University of Hong Kong}\\
{\small Hong Kong, China}\\
{\small\href{mailto:215010026@link.cuhk.edu.cn}{\nolinkurl{215010026@link.cuhk.edu.cn}}}
\and
Qiqi Xu\\
{\small Renmin University of China}\\
{\small Beijing, China}\\
{\small\href{mailto:xuqiqi_cam@163.com}{\nolinkurl{xuqiqi_cam@163.com}}}}
\date{December 2026}

\begin{document}
\maketitle

\begin{abstract}
\noindent
AI developers compete on the benchmarks that third-party composite indices reward. Using an archive of the Artificial Analysis leaderboard, we recover the composition of its Intelligence Index day by day and study the ten benchmarks that entered it in four revisions in 2025--26. The descriptive finding is robust: comparing models of the same general capability, those released after a benchmark enters score 0.37 standard deviations higher on it, relative to benchmarks whose index status did not change (95\% interval 0.28--0.47 when the ten benchmark-revisions are the units of treatment). The rise is absent before inclusion, holds within models and model families and against controls from the same domain class, does not reflect AA's re-scoring, and is confined to reasoning models. Whether the index causes it is not identified. The main alternative is that new benchmarks improve quickly anyway, and the answer depends on the comparison: net of young benchmarks that no index rewards, the effect is small and insignificant; net of those that no developer reports, it is about 0.4, a contrast that rests on two frontier-mathematics benchmarks near their floor. A larger rise among models released longer after inclusion, and a relation with the index weight a benchmark gains, point the same way but are weaker.
\end{abstract}


\section{Introduction}

Quality certifiers shape the products they rate. Hospitals respond to report cards, schools to accountability tests, universities to rankings and issuers to rating criteria \citep{dranove2003,jacob2005,neal2010,lucasmith2013,benmelech2009}. When the certifier rewards some dimensions of quality and not others, effort shifts toward what is measured---the multitask problem of \citet{holmstrom1991} and \citet{baker1992}, and the core of Goodhart's law \citep{goodhart1975,campbell1979}. Whether this reallocation destroys value depends on whether the rewarded dimensions are ones buyers care about.

Frontier artificial intelligence is now a market of this kind. Buyers cannot easily evaluate a language model's capability themselves, and third-party evaluators summarise performance in composite indices that developers quote at launch and buyers, investors and the press read. One of the most widely cited, the Artificial Analysis (AA) Intelligence Index, is a weighted average of seven to eleven benchmarks that AA runs on essentially every major model. AA changes the composition every few months, adding and removing benchmarks. Each change moves the reward for performing well on a specific test while leaving the test, the evaluator and the rest of the market unchanged. That would be an ideal setting for measuring how producers respond to a certifier's weights but for one feature this paper documents: many benchmarks enter the index soon after they are published, so a change in weight often coincides with a benchmark being new.

\begin{figure}[t]\centering
\includegraphics[width=\linewidth]{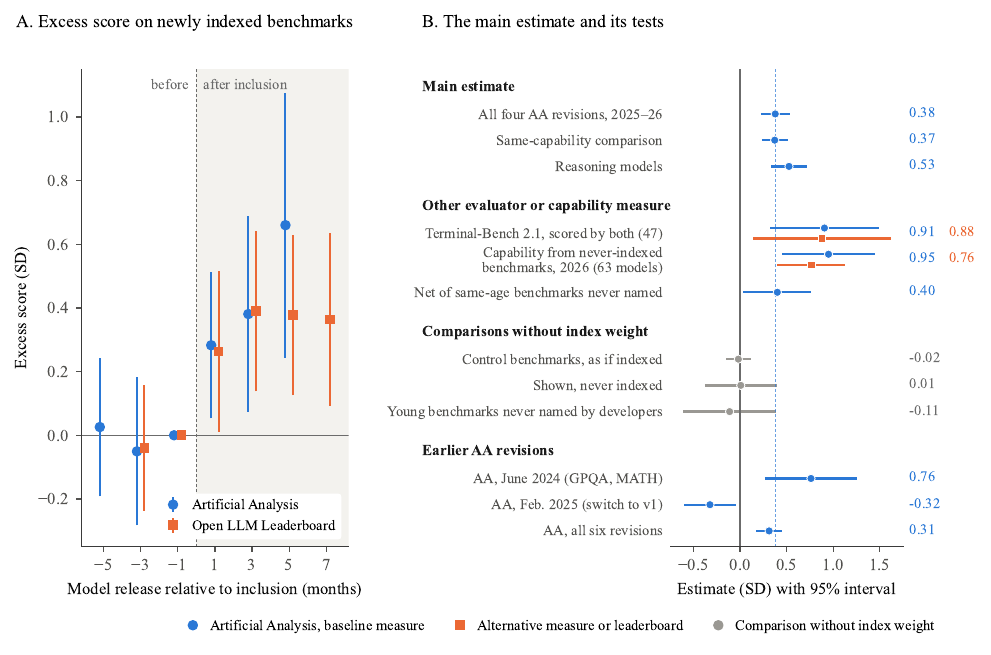}
\caption{The main result and its tests. Panel A: excess score of newly relative to already indexed benchmarks by two-month release bin, relative to the bin before inclusion (Artificial Analysis by release date, Open LLM Leaderboard by submission date). Panel B: estimates with 95\% intervals; the dotted line is the main estimate. ``Same capability'' compares models of the same capability (Section~\ref{sec:extrap}); it was chosen after the analysis began. Paired rows compare two measurements on the same models: blue uses AA's harness or AA's control benchmarks, orange Vals' harness or capability measured on Epoch AI evaluations that no index rewards. Grey rows carry no index weight: control benchmarks treated as if newly indexed, evaluations AA displays but never indexed, and young benchmarks that no index rewards and no developer has named, one month after launch (Section~\ref{sec:attention}). Intervals are clustered by developer or repository owner. SD: standard deviations of the pre-event residual.}\label{fig:overview}
\end{figure}

This paper uses these changes as events. We reconstruct an archive of the public leaderboard from January 2024 to November 2026 and recover the index composition from the data: in every 2025 snapshot, a regression of the published index on component scores fits exactly, with weights of $1/6$, $1/8$ or $1/10$, which dates each change to the day. Because AA scores older models on a benchmark when it is added, every newly indexed benchmark has scores for models developed before and after its inclusion. We define a model's \emph{excess score} on a benchmark as its score minus what its performance on benchmarks whose index status did not change predicts. We then compare excess scores before and after inclusion, for newly indexed relative to already-indexed benchmarks, in a stacked difference-in-differences design. Figure~\ref{fig:overview} summarises the argument and the main numbers.

Comparing models of the same general capability (Section~\ref{sec:extrap}), those released after a benchmark enters the index score 0.37 standard deviations of the pre-event residual above earlier models on it, relative to benchmarks whose status did not change. Because the treatment varies across only ten benchmark-revisions, we also treat these, rather than the 54 developers, as the units of inference; a Conley--Taber interval then runs from 0.28 to 0.47, and a randomisation test that reassigns inclusion within revisions gives $p<0.001$ (Section~\ref{sec:inference}). A linear first stage yields a similar 0.378, but the mapping from capability to scores bends in opposite directions for hard new benchmarks and for saturating controls, so we prefer comparisons among models of the same capability, which range from 0.24 to 0.37. The gap is flat before inclusion and widens afterwards (Figure~\ref{fig:core}). It survives comparisons within models (0.38) and within model families (0.35), does not depend on how AA re-scores models over time (0.37 with each model's first published score), and is confined to reasoning models, where it reaches 0.53 while non-reasoning models show none ($-0.01$, or an insignificant 0.13 with a common first stage). At the two 2025 revisions, where the weights are exact, it amounts to about 1.0 to 1.3 index points. An independent evaluator measures the same effect with its own harness, and capability measured on Epoch AI evaluations that no index rewards gives a similar estimate for the 2026 events. The pattern also appears on the Hugging Face Open LLM Leaderboard, whose added benchmarks had been public for years (0.38; Section~\ref{app:openllm}), while the archive's two earlier AA revisions point in opposite directions (0.76 and $-0.32$; Appendix~\ref{app:early}).

Whether the rise is a response to the index is harder to establish, because most benchmarks entered the index within months of their publication and new benchmarks improve quickly on their own. Young benchmarks that Vals runs but no index rewards rise by a similar amount soon after launch, and when the comparison is matched on age or calendar period the inclusion effect does not exceed theirs. Launch materials for 578 model releases---the Hugging Face model card a week after the repository was created, or the official announcement---locate that early rise among benchmarks that developers already name, and measured against the young benchmarks that no developer had named, the inclusion effect is 0.40 (SE 0.19, wild $p=0.06$; Figure~\ref{fig:launch}). The contrast is fragile, however. A specification curve over 40 versions of the comparison (Figure~\ref{fig:speccurve}) shows that the conclusion turns on which young benchmarks serve as the counterfactual: net of all of them the median estimate is 0.09 and no version is significant at 5\%, whereas net of the never-named ones the median is 0.40. The never-named group is small, and its flat average combines an agentic benchmark that rises without any index weight with two FrontierMath tiers on which most models score near zero; without FrontierMath the contrast largely disappears (Section~\ref{sec:attention}). Developers, meanwhile, cite the index itself increasingly often, from no release in 2024 to a third of releases in the second half of 2026.

Several further patterns are consistent with a response to the index without settling it. The rise is larger among models released longer after inclusion (0.53 three or more months after), as a response that takes time would predict, although release dates do not record when development began. It also increases with the index weight a benchmark gains, but much of that variation comes from continuing benchmarks whose weight fell when the index expanded, and among the newly indexed benchmarks themselves the relation is weak: Terminal-Bench 2.1, one of the two benchmarks that gained the most weight (1/6), responds little in the same-capability comparison (0.13), while $\tau^3$-Banking, at 1/12, responds most. A simple model of how developers divide effort between general capability and benchmark-specific skill (Section~\ref{sec:model}) separates the weight a benchmark carries in the index from its mere display. Evaluations that AA displays but never indexes show no response (0.01), and models released between a benchmark's publication and its inclusion show no excess score, which argues against an immediate response to publication. The response also rises with a model's rank rather than peaking near a rank threshold.

Two questions remain open in these data. Whether scores fall back once a benchmark leaves the index cannot be tested reliably, because AA largely stops evaluating new models on removed benchmarks and the decline that an independent evaluator records is mostly explained by benchmark ceilings (Appendix~\ref{sec:removal}). And the paper draws no welfare conclusions: post-inclusion excess scores remain as predictive of capability on never-indexed evaluations as before and are associated with launch-period usage, but comparisons across models cannot recover what buyers would pay for a shift that all post-inclusion models share (Appendix~\ref{sec:value}).

Taken together, the evidence supports a descriptive claim more firmly than a causal one. Throughout, the same-capability comparison serves as the primary descriptive estimate and the comparison with young never-indexed benchmarks as the primary test of the causal interpretation; both were chosen in the course of the analysis. The descriptive claim is established: scores on a benchmark rise by 0.24 to 0.38 standard deviations relative to general capability after it enters the index, within models and model families and with inference at the level of the ten treated benchmark-revisions. The interpretation that developers respond to the weight the index gives a benchmark is consistent with the data but not identified, since the placebo comparison favours it only when benchmarks that developers already report are treated as part of the response, and the remaining patterns are weak. A further revision adds only two or three treated benchmarks, so a test on future revisions would need to pool several.

The paper contributes in four ways. It shows that the composition of a leading AI index can be recovered from public data alone, which makes such indices auditable. It documents the rise in scores on newly indexed benchmarks with checks specific to AI evaluation---evaluator harnesses, reasoning models, model families, capability measured on never-indexed benchmarks and benchmark age. It uses developers' release-time launch materials to show how the early progress of new benchmarks relates to developer attention, and how often developers cite the index itself. And it separates index weight from display, showing that visibility without weight induces no response, while setting out what further evidence would be needed to attribute the rise to the index. One practical implication stands apart from the causal question: evaluators that stop scoring removed benchmarks discard the most informative test of whether targeting reverses. Section~\ref{sec:lit} reviews the related work.

\section{Related literature}\label{sec:lit}

The paper connects three bodies of work that have so far developed largely apart: the economics of certification and rankings, the economics of performance measurement and gaming, and the machine-learning literature on benchmarks. It also relates to recent theory on benchmark design and to the emerging economics of AI markets.

\subsection{Certification, disclosure and rankings}
Quality certification exists because buyers cannot observe quality directly \citep{akerlof1970,viscusi1978}, and theory has long recognised that a certifier may prefer to reveal only coarse information \citep{lizzeri1999}; \citet{dranove2010} survey the resulting literature on disclosure and certification. Empirical work across many markets confirms that public quality measures move both buyers and sellers, shifting consumer choice among health plans and hospitals \citep{jinsorensen2006,pope2009}, disciplining experts through reputation \citep{hubbard2002} and improving restaurant hygiene enough to reduce food-borne illness \citep{jinleslie2003}. The same literature shows, however, that suppliers often improve the measure more than the underlying quality. Cardiac surgery report cards led providers to select healthier patients \citep{dranove2003}, airlines adapted their internal practices to published on-time statistics \citep{forbes2015}, and college rankings reshaped both applications and institutional behaviour \citep{monks1999,bowman2009,lucasmith2013}, a process sociologists call reactivity \citep{espeland2007}. Related distortions appear on online platforms, where ratings drift upward because raters bear social costs of giving low scores \citep{filippas2022}, and in credit markets, where rating criteria and competition among raters affect rating quality \citep{beckermilbourn2011,griffintang2012} and where rating shopping and conflicts of interest can inflate ratings \citep{skreta2009,mathis2009,bolton2012}.

Two features distinguish the present setting from these markets. The certifier repeatedly and observably changes \emph{which} dimensions it rewards while the tests themselves and the evaluation procedure stay fixed, so that the response to its weights can in principle be separated from the response to disclosure as such. And the outcome of interest---the score on a specific test---is measured for every product before and after each change, alongside a market outcome, usage, which can show whether targeted improvements are associated with demand even though it cannot reveal what buyers would pay for them.

\subsection{Performance measurement, multitasking and gaming}
When agents are rewarded on a subset of measurable outputs, effort shifts toward those outputs \citep{kerr1975,holmstrom1991,baker1992}, and the optimal contract trades the resulting distortion against measurement precision \citep{bgm1994,prendergast1999}. Versions of the same idea run through Goodhart's law in monetary policy \citep{goodhart1975}, Campbell's law in programme evaluation \citep{campbell1979}, the Lucas critique \citep{lucas1976} and the audit culture of performance targets \citep{strathern1997}, and \citet{manheim2018} classify the mechanisms through which optimising a proxy degrades it.

Empirical studies of public programmes bear this out. Explicit performance standards in job-training programmes are only weakly related to programme impacts \citep{heckman2002} and invite strategic timing of reported outcomes \citep{courty2004}, while waiting-time targets in English health care produced gaming alongside genuine improvement \citep{bevanhood2006}. The closest analogue to the present setting is school accountability. High-stakes testing in Chicago raised measured achievement partly through test-specific skills and the strategic exclusion of students \citep{jacob2005}, and in some cases through outright manipulation \citep{jacoblevitt2003}; schools also reshaped discipline around testing dates \citep{figlio2006} and concentrated effort on students near proficiency thresholds \citep{reback2008,neal2010}. National accountability raised scores in some tested subjects \citep{deejacob2011}, and teacher incentive experiments find gains on incentivised tests that fade in one setting \citep{glewwe2010} but extend to non-incentivised subjects in another \citep{muralidharan2011}; \citet{koretz2017} documents the score inflation that results.

Firms respond to measurement in similar ways. Managers manage earnings to avoid losses and meet thresholds \citep{burgstahler1997,degeorge1999}, and salespeople shift sales across fiscal years in response to non-linear contracts \citep{oyer1998} or time deals around commission schedules \citep{larkin2014}. These studies identify gaming from discontinuities in a reward schedule, whereas the variation used here is a change in which outcome is rewarded at all.

Our design mirrors the accountability studies. A test is added to or removed from the high-stakes measure, and performance on it is compared with performance on tests whose stakes did not change. The AI market adds two things. Producers are firms competing for buyers rather than public agencies, so the welfare question could in principle be asked in terms of demand, although this paper does not answer it. And the same design can be applied to several certifiers, which addresses external validity directly. The finding that the response concentrates near the top of the ranking contrasts with the proficiency-threshold responses in schools \citep{neal2010}, where the reward is a pass mark rather than a rank.

\subsection{Benchmarks and evaluation in machine learning}
A long line of work asks whether progress on shared benchmarks overstates progress on the underlying task. Reusing a test set adaptively can overfit it in principle \citep{dwork2015,blumhardt2015}. In practice, re-collected test sets show sizeable accuracy drops but largely preserved model rankings \citep{recht2019,roelofs2019}. Critiques of leaderboard culture argue that single-number rankings misrepresent what users value \citep{ethayarajh2020}, that benchmarks are narrow \citep{raji2021}, and that evaluation practice is often flawed \citep{liao2021,bowmandahl2021}. Responses include dynamic and adversarial benchmarks \citep{kiela2021} and holistic evaluation suites \citep{liang2023}. Benchmarks also saturate quickly \citep{ott2022}. For language models, \citet{akhtar2026} find that about half of sixty widely used benchmarks no longer separate frontier models and that private test sets do not prevent saturation.

A second strand measures data contamination and score inflation. It does so through detection methods \citep{sainz2023,golchin2024,oren2024,deng2024,xu2024}, through performance before and after training cutoffs \citep{roberts2024}, through fresh re-creations of established benchmarks \citep{zhang2024gsm1k,haimes2024,mirzadeh2025}, and through continuously refreshed benchmarks \citep{white2025,jain2025}. Human-preference leaderboards \citep{chiang2024} have their own vulnerabilities: private testing and selective disclosure \citep{singh2025}; automatic evaluators that stand in for human judges favour longer answers, a bias that length controls correct \citep{dubois2024}.

A third strand models benchmark scores with latent capabilities. Language-model capabilities have a low-dimensional structure \citep{burnell2023,ruan2024}, item-response models can compress benchmarks \citep{polo2024}, latent-capability models stitch benchmarks over time \citep{ho2025}, and structural and predictive tests of benchmark validity can disagree for economically oriented benchmarks \citep{zhu2026}. We use this idea in reverse: general capability, measured on benchmarks whose stakes did not change, is the counterfactual for performance on a benchmark whose stakes did, and a four-parameter item-response model \citep{embretson2000} guards against ceilings.

Relative to these literatures, the paper does not ask whether scores are inflated in general. It asks whether the \emph{incentive weight} a benchmark carries in a widely read composite changes what developers achieve on it. The distinction matters for evaluators: leakage can be addressed by refreshing test items, whereas a response to incentives calls for decisions about how weights are set, how often benchmarks are rotated and whether removed benchmarks continue to be scored.

\subsection{Strategic responses to metrics and theories of benchmark design}
Computer scientists have formalised how agents respond to the metrics used to judge them. Strategic classification studies agents who manipulate features to pass a classifier \citep{hardt2016,milli2019}. \citet{kleinberg2020} ask when a scoring rule induces productive rather than gaming effort, and performative prediction studies models whose deployment changes the data they predict \citep{perdomo2020,hardt2022}. In reinforcement learning, optimising a learned proxy reward eventually lowers true reward---reward hacking \citep{amodei2016,skalse2022,gao2023}.

Closest to this paper are recent theories of AI benchmark design. \citet{haupt2026} derive the optimal aggregation of benchmark items in a principal--agent framework that trades off welfare, improvability and variance. \citet{chen2026} study how leaderboard rankings change when developers post-train strategically toward the benchmark, which is the behaviour this paper measures. \citet{gordienko2026} use social choice theory to ask how hard it is to rig a leaderboard. \citet{gans2026ajd} shows how benchmarks can misstate deployment value when task distributions differ. \citet{raman2026} document contest-like convergence on a human-preference leaderboard. Because the payoff to the index comes largely through rank, the setting is also a rank-order tournament \citep{lazear1981}, and evidence from innovation contests shows that the response to competition depends on the number and position of competitors \citep{boudreau2011}. Our finding that the response rises with a model's rank speaks to this literature. These theories take the response as a primitive. Our contribution is empirical: it documents how scores on newly rewarded benchmarks move, tests whether the movement is a response to the reward, and sets out the evidence still needed to decide.

\subsection{The economics of AI markets}
Finally, the paper adds to the economics of AI markets and their measurement \citep{agrawal2019,brynjolfsson2019}. Recent work studies pricing, supply and demand in the market for language-model APIs \citep{demirer2025} and the price--performance frontier of models \citep{gundlach2025}. Both rely on benchmark scores, or composite indices of them, as measures of quality. If those scores respond to the composition of the index, quality-adjusted price indices and demand estimates inherit the response. The estimates here show that scores do respond to the composition of an index; whether price indices and demand estimates are distorted depends on how users value the targeted gains, which this paper does not measure.

\section{Setting: the Artificial Analysis Intelligence Index}\label{sec:setting}

Artificial Analysis runs a fixed battery of benchmarks on essentially every widely available language model and publishes the results with prices and speeds. Its headline number, the Intelligence Index, is a weighted average of a subset of the benchmarks. Developers quote it in launch announcements. AA states that it uses held-out and self-built evaluations partly because doing so ``reduces the ability for labs to game evaluations'' \citep{aa_method}.

\begin{figure}[t]\centering
\includegraphics[width=\linewidth]{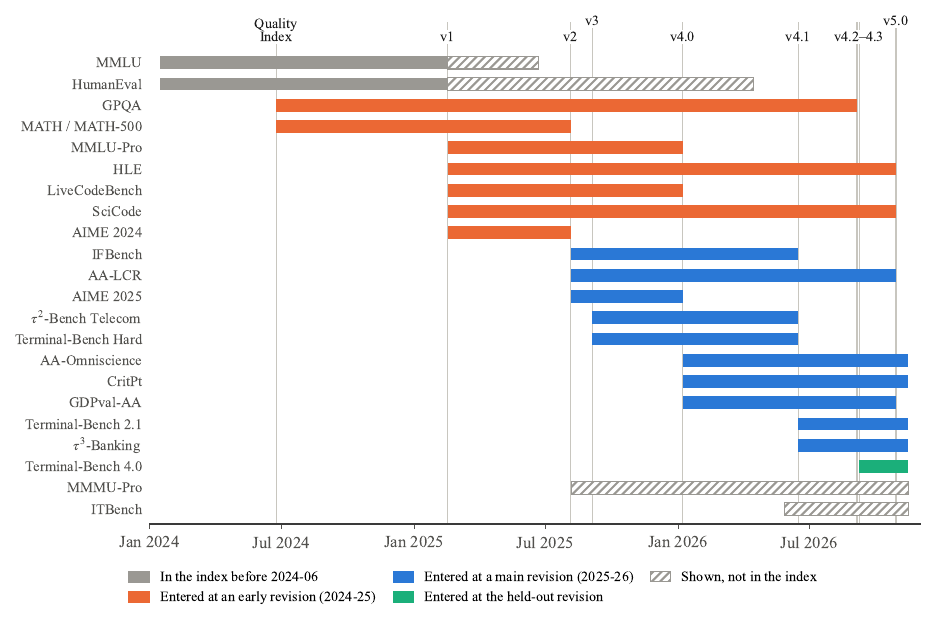}
\caption{Benchmarks in the Artificial Analysis index, 2024--2026, recovered from the archived leaderboard. Vertical lines mark index revisions. Bars are coloured by the revision at which the benchmark entered: the two early revisions (Appendix~\ref{app:early}), the four main revisions, and the held-out revision. Hatched bars: scores shown on the leaderboard while the benchmark carries no index weight, including HumanEval after it left the index. The GPQA bar combines the Quality Index version and GPQA Diamond, and the MATH bar combines MATH and MATH-500. Benchmarks not listed as removed by version 5.0 are assumed to remain in the index.}\label{fig:timeline}
\end{figure}

\begin{table}[t]\centering\small
\caption{Index composition changes and models scored around each event}\label{tab:events}
\begin{threeparttable}
\begin{tabular}{llllrr}
\toprule
Version & Date & Benchmark & Change & Pre (6m) & Post (6m) \\
\midrule
v2 & 2025-08-05 & IFBench & in & 89 & 193 \\
v2 & 2025-08-05 & AA-LCR$^{\dagger}$ & in & 90 & 193 \\
v2 & 2025-08-05 & AIME 2025 & in (replaces AIME 2024) & 88 & 169 \\
v2 & 2025-08-05 & MATH-500 & out & 110 & 4 \\
v2 & 2025-08-05 & AIME 2024 & out & 109 & 4 \\
v3 & 2025-09-04 & $\tau^2$-Bench Telecom & in & 118 & 186 \\
v3 & 2025-09-04 & Terminal-Bench Hard & in & 117 & 187 \\
v4.0 & 2026-01-07 & AA-Omniscience$^{\dagger}$ & in & 190 & 178 \\
v4.0 & 2026-01-07 & CritPt & in & 190 & 181 \\
v4.0 & 2026-01-07 & GDPval-AA$^{\dagger}$ & in & 176 & 175 \\
v4.0 & 2026-01-07 & MMLU-Pro & out & 193 & 0 \\
v4.0 & 2026-01-07 & LiveCodeBench & out & 193 & 0 \\
v4.0 & 2026-01-07 & AIME 2025 & out & 193 & 0 \\
v4.1 & 2026-06-16 & Terminal-Bench 2.1 & in & 88 & 115 \\
v4.1 & 2026-06-16 & $\tau^3$-Banking & in & 88 & 113 \\
v4.1 & 2026-06-16 & IFBench & out & 182 & 12 \\
v4.1 & 2026-06-16 & $\tau^2$-Bench Telecom & out (replaced) & 181 & 11 \\
v4.1 & 2026-06-16 & Terminal-Bench Hard & out (replaced) & 180 & 10 \\
v4.2 & 2026-09-05 & GPQA Diamond & out & 228 & 4 \\
v4.2 & 2026-09-05 & AA-Briefcase$^{\dagger}$ & in & 57 & 10 \\
v4.2 & 2026-09-05 & GDP.pdf & in & n/a & n/a \\
v4.3 & 2026-09-08 & Terminal-Bench 4.0 & in & 139 & 62 \\
\bottomrule
\end{tabular}
\begin{tablenotes}\footnotesize
\item \emph{Notes:} Dates are the first archived snapshot with the new composition, recovered by regressing the published index on component scores. Pre (6m) and Post (6m) count models released in the six months before and after the event that carry an AA score on the benchmark; n/a: not in the archive's model records. The 2024 and February 2025 revisions are in Table~\ref{tab:early}. $^{\dagger}$ Built by AA and introduced at or shortly before inclusion. Terminal-Bench 4.0 is held out of the main sample (Section~\ref{sec:general}); AA-Briefcase has too few post-event models. Version 5.0 (2026-10-29) is discussed in Section~\ref{sec:removal}.
\end{tablenotes}
\end{threeparttable}
\end{table}

\paragraph{Version history recovered from the data.} AA documents its 2026 versions on its methodology page; earlier versions survive only in archived pages. We recover every version from the archive by regressing the published index on all component scores populated in a snapshot, using models whose index is not flagged as estimated. In all 2025 snapshots the fit is exact ($R^2=1.000$), the coefficients equal the published weights, and excluded benchmarks have coefficients of zero to three decimals.
\begin{itemize}
\item The Quality Index (2024). Until June 2024 the published index combined MMLU \citep{hendrycks2021}, HumanEval \citep{chen2021codex} and the Chatbot Arena rating \citep{chiang2024}. On 2024-06-24, the first snapshot that shows GPQA and MATH \citep{hendrycks2021math}, the three-component fit breaks; from July 2024 GPQA and MATH carry large coefficients. This index is not an exact linear combination of the displayed scores ($R^2$ between 0.83 and 0.99), so its weights are not recovered, but its membership is.
\item Version 1 (from 2025-02-16) weights MMLU-Pro \citep{wang2024mmlupro}, GPQA Diamond \citep{rein2024} and Humanity's Last Exam (HLE; \citealp{phan2025}) at $1/6$, and LiveCodeBench \citep{jain2025}, SciCode \citep{tian2024}, AIME 2024 and MATH-500 at $1/8$.
\item Version 2 (2025-08-05) adds IFBench \citep{pyatkin2025}, AA-LCR and AIME 2025 and drops AIME 2024 and MATH-500, with eight benchmarks at $1/8$.
\item Version 3 (2025-09-04) adds $\tau^2$-Bench Telecom \citep{barres2025} and Terminal-Bench Hard \citep{merrill2026}, with ten benchmarks at $1/10$.
\item Version 4.0 (2026-01-07) adds AA-Omniscience, CritPt \citep{critpt2025} and GDPval-AA, built on OpenAI's GDPval \citep{patwardhan2025}. From this version, AA groups benchmarks into four categories of 25\% each, and the regression coefficients match this structure: scientific reasoning (HLE 1/8, GPQA and CritPt 1/16 each), coding (Terminal-Bench Hard 1/6, SciCode 1/12), agents (GDPval-AA 1/6, $\tau^2$-Bench 1/12) and general knowledge (AA-Omniscience 1/8, IFBench and AA-LCR 1/16 each). The fit is close ($R^2\ge 0.994$) but not exact, because AA rescales some components, so these weights are inferred from the category structure rather than read directly from the regression (Appendix Table~\ref{tab:weights}).
\item Version 4.1 (2026-06-16) adds Terminal-Bench 2.1 and $\tau^3$-Banking \citep{barres2025} and drops IFBench, $\tau^2$-Bench Telecom and Terminal-Bench Hard. Version 4.2 (2026-09-05) drops GPQA and adds AA-Briefcase and GDP.pdf; 4.3 (2026-09-08) adds Terminal-Bench 4.0; 5.0 (2026-10-29) drops HLE, SciCode, AA-LCR and GDPval-AA and adds HLE Diamond, CritPt v2 and Terminal-Bench Science.
\end{itemize}
The first snapshot with a new composition coincides with a same-field rescaling of the index, which dates each change independently. Figure~\ref{fig:timeline} shows which benchmarks were in the index at each date, and Table~\ref{tab:events} lists the events. AA also publishes Coding, Math and Agentic sub-indices; recovered the same way, their compositions change on the date of a main-index revision or within six weeks of it (Appendix~\ref{app:subindex}).

\paragraph{Scoring practices.} When a benchmark enters, AA scores it retroactively on most models on its leaderboard, including deprecated ones; this gives pre-event scores. When a benchmark leaves, AA usually stops scoring new models on it: across the January 2026 removals, no model released afterwards has an AA score on MMLU-Pro, LiveCodeBench or AIME 2025. The exception is HumanEval, which left the index in February 2025 but was scored for new models into 2026.

\section{A model of targeting}\label{sec:model}
The model describes what a response to the index would look like and organises the tests that follow. Whether the observed rise is such a response is the question that Sections~\ref{sec:general} and~\ref{sec:mech} take up.

\paragraph{Set-up.} A developer releases a model whose score on benchmark $b$ is
\begin{equation}
s_b=\lambda_b\theta+\gamma_b E_b+\varepsilon_b ,
\end{equation}
where $\theta$ is general capability, $E_b\ge0$ is a benchmark-specific skill stock (the format, task distribution, grader or tool protocol that $b$ rewards) and $\gamma_b$ measures how cheaply that skill moves the score---the benchmark's \emph{targetability}. Specific skill is built by effort $e_b$ and carried across model generations: $E_{b,t}=(1-\delta)E_{b,t-1}+e_{b,t}$. The developer's payoff is
\begin{equation}
\Pi=\pi\Big(\theta+\textstyle\sum_b u_bE_b\Big)+\mu\textstyle\sum_b w_b s_b+\nu\textstyle\sum_b v_b s_b-\frac{\kappa}{2}\textstyle\sum_b e_b^2-C(\theta),
\end{equation}
where $w_b$ is the benchmark's index weight, $v_b\in\{0,1\}$ indicates that the evaluator displays it, $u_b$ is buyers' valuation of benchmark-specific skill, and $\mu$ and $\nu$ are the developer's returns to index points and to displayed scores. With $\pi$ linear (slope one), effort chosen period by period is $e_b^*=[u_b+\gamma_b(\mu w_b+\nu v_b)]/\kappa$, and the steady-state skill stock is $E_b^*=e_b^*/\delta$. (A forward-looking developer scales $1/\kappa$ by the discounted persistence of skill, $1/[1-\zeta(1-\delta)]$ with discount factor $\zeta$, which leaves the predictions unchanged.) With separable costs, benchmark-specific effort does not crowd out general capability; the extensions below relax this.

\paragraph{Extensions: a shared budget and rank-based rewards.} Post-training compute, data and evaluation effort are scarce, so benchmark-specific efforts compete. Replacing the separable cost with $\frac{\kappa}{2}\sum_b e_b^2+\frac{\eta}{2}\big(\sum_b e_b+e_\theta\big)^2$, the first-order conditions become $\kappa e_b+\eta\big(\sum_c e_c+e_\theta\big)=u_b+\gamma_b(\mu w_b+\nu v_b)$. Raising $w_b$ raises $e_b$ and, through the common term, lowers effort on every other benchmark and on general capability. Two consequences follow for the design. First, controls are not untouched: when a benchmark enters, effort on the controls falls, so the treated-minus-control difference measures the reallocation of effort toward the new benchmark---the object of the multitask problem---and overstates the effect on the new benchmark alone by the crowd-out on the controls. Second, when the index expands and the controls' weights fall (from 1/6 to 1/8 for GPQA, HLE and MMLU-Pro in August 2025, from 1/8 to 1/10 in September 2025), their own effort falls as well. If the dose relation of Section~\ref{sec:mech} applies to controls, a loss of 0.025 to 0.042 in weight lowers their excess scores by about 0.07 to 0.11, so up to a third of the 2025 estimates could reflect controls losing weight rather than new benchmarks gaining it. The crowd-out through the shared budget is not separately identified; control benchmarks treated as if newly indexed show no systematic movement relative to each other (Section~\ref{sec:inference}), which limits but does not exclude it. Rewards need not be linear in index points either. If publicity and demand go mostly to the top of the ranking, the return to an index point is $\mu R'(I)$ with $R$ convex near the top, and effort rises with a model's rank; this matches the larger excess scores of top-ranked models (Appendix~\ref{app:launchres}), although rank is itself partly determined by the excess score.

\paragraph{Predictions.}
\begin{enumerate}
\item \emph{Weight and display.} Under separable costs ($\eta=0$) and holding $\theta$ fixed, a change in status shifts the long-run excess score by
\begin{equation}
\Delta s_b^{\text{excess}}=\frac{\gamma_b^2}{\kappa\delta}\big(\mu\Delta w_b+\nu\Delta v_b\big)\equiv A\,\Delta w_b+B\,\Delta v_b .\label{eq:AB}
\end{equation}
A new benchmark's inclusion changes $w_b$ and $v_b$; a reweighting changes only $w_b$; a displayed-but-never-indexed evaluation changes only $v_b$. Together these events identify $A$ and $B$. With a shared budget ($\eta>0$) the same events identify the total relative reallocation toward the benchmark, including effort withdrawn from the controls, rather than $A$ and $B$ themselves.
\item \emph{Dynamics.} Effort reaches released models only through development, and specific skill depreciates. If a share $\rho$ of the gap to the new steady state closes per month, the excess score follows $\beta(t)=\beta_\infty(1-e^{-\rho t})$ after inclusion and the mirror image after removal.
\item \emph{Heterogeneity.} Responses are larger where $\gamma_b$ is high (cheap in-distribution data, format-sensitive graders) and where $\mu$ is high. If the return to index points comes from rank, two shapes are possible: with a discrete threshold (a top-$K$ cut-off or a headline placing), $\mu$ peaks near the threshold; with rewards concentrated at the top, $\mu$ rises with rank. The data favour the second (Appendix~\ref{app:launchres}).
\item \emph{Value.} In demand data, the ratio $\varphi$ of the effect of excess score to the effect of general capability measures buyers' valuation of benchmark-specific skill relative to general capability. Harmful targeting requires $\varphi$ near zero, or a fall in $\varphi$ after inclusion.
\end{enumerate}

\section{Data}\label{sec:data}

\paragraph{Leaderboard archive.} The main source is an archive of the AA leaderboard covering 728 days between 2024-01-16 and 2026-11-15 (215,945 model-snapshot rows), assembled from archived copies of its public pages in the Internet Archive and supplemented by data obtained directly from AA. Coverage is daily from 2025; in 2024 it is sparser, 4 to 22 days a month, which is enough to date composition changes. Release dates missing from 2024 snapshots are taken from later snapshots of the same model. Each snapshot embeds full model records: release dates, developers, the index and every published benchmark score. We drop 21 snapshots that embed only a partial model list.

\paragraph{One scoring vintage per benchmark.} AA occasionally rescales a benchmark for all models at once. For example, all Terminal-Bench Hard scores rose by 1.3 points on 2026-01-22, with a rank correlation of 1.000. We therefore read each benchmark from a single reference snapshot, the latest with at least 95\% of its peak coverage, so that all models on a benchmark share one scoring vintage. The unit of observation is a model configuration; reasoning-effort tiers of one model are listed separately, and we cluster by developer.

\paragraph{Other sources.}
\begin{itemize}
\item The archived results table of the Hugging Face Open LLM Leaderboard v1 (6,896 models, frozen 2024-06-25).
\item Vals.ai's published evaluations (latest run per model).
\item Epoch AI's own benchmark runs \citep{epoch_hub} and MathArena's competition leaderboards.
\item OpenRouter weekly token volumes from archived copies of its public rankings pages.
\item The catalogue of 1.12 million public Hugging Face datasets.
\item Epoch AI's benchmark metadata, which dates the release of the benchmarks it runs.
\item Developers' launch materials for 578 model releases, 2024--26 (Appendix~\ref{app:launch}): 473 Hugging Face model cards as of a week after the repository was created, and 105 official announcements or model cards of OpenAI, Anthropic, Google, xAI and Amazon. A dictionary of benchmark names records which benchmarks each release reports and whether it cites Artificial Analysis.
\end{itemize}
Models are matched across sources by normalised name, with AA release dates. Matching by name is error-prone; Vals reports only the latest run per model, and OpenRouter covers only part of the API market. Release dates proxy for the end of development, and AA's knowledge-cutoff field covers too few models to replace them (161 models, three of them post-event with a later cutoff). Whether a developer named a benchmark is read from launch materials with a dictionary of benchmark names, which can miss variants and reporting outside model cards and announcements; Hugging Face model cards are taken as of a week after the repository was created, and 17 small organisation accounts returned no repositories because the Hugging Face API became unreachable during collection. A mention in a launch card captures public salience rather than the compute or data devoted to a benchmark.

\section{Empirical strategy}\label{sec:design}

\paragraph{Stacks.} Each inclusion event $e$ defines a stack with treated benchmarks $\mathcal T_e$ entering on $t_e$, control benchmarks $\mathcal C_e$ whose status does not change in the window, and a release-date window that ends before any control changes status. Controls are GPQA, HLE, SciCode, MMLU-Pro and LiveCodeBench for the 2025 events; GPQA, HLE, SciCode, IFBench, AA-LCR, $\tau^2$-Bench and Terminal-Bench Hard for January 2026; and HLE, SciCode, AA-LCR, AA-Omniscience and CritPt for June 2026.

\paragraph{Excess scores.} Proportion scores are converted to logits, and all scores are standardised on pre-event models. For each outcome benchmark $b\in\mathcal T_e\cup\mathcal C_e$, we regress its score on the other controls using pre-event models only, predict for all models, and divide the residual by its pre-event SD. Fitting on pre-event models keeps the mapping from capability to scores free of any response to inclusion. As a robustness check, a four-parameter logistic item-response model with benchmark-specific floors and ceilings replaces this first stage (Section~\ref{sec:main}).

\paragraph{Estimation.} The estimating equation is
\begin{equation}
r_{mbe}=\alpha_{be}+\delta_e\,\text{Post}_{me}+\beta\,\text{Treated}_{be}\times\text{Post}_{me}+u_{mbe},
\end{equation}
with stack-by-benchmark effects and stack-specific post effects that absorb common drift in excess scores. Standard errors are clustered by developer (54 clusters). Because the excess score is a generated variable, we also report a full-pipeline bootstrap that resamples developers and reruns every step. The event-study version uses two-month release-date bins and omits the bin before the event. Stacking clean comparisons by event avoids the negative-weighting problems of two-way fixed effects with staggered timing \citep{goodmanbacon2021,dechaisemartin2020,callaway2021,sunabraham2021,borusyak2024,cengiz2019,roth2023}. We assess parallel trends with the relative-magnitudes bounds of \citet{rambachan2023}, and we report a version that weights each stack equally, following the discussion of stacked weights in \citet{wing2024}. Wild-cluster-bootstrap $p$-values follow \citet{cameron2008} and \citet{mackinnon2017}. The full-pipeline bootstrap accounts for the estimation error that the first step passes on to the second \citep{murphytopel1985}. The first specification estimated was the pooled estimate over the four main revisions with this linear first stage, clustered by developer; it is kept as the reference point throughout. Because the first stage bends (Section~\ref{sec:extrap}), the primary descriptive estimate is the same-capability comparison, chosen after the bend was observed; neither specification was pre-registered. Six estimates carry the main claim (Appendix Table~\ref{tab:inference}, Panel C), and we report Holm-adjusted $p$-values for them \citep{holm1979}.

\paragraph{Threats.} The identifying assumption is that, absent the change, excess scores on treated benchmarks would have evolved like those on controls. Five threats are specific to this setting:
\begin{enumerate}
\item AA might add benchmarks on which progress is about to accelerate. The event study tests this, and so does the second leaderboard, where the added benchmarks were years old.
\item Inclusion coincides with visibility and, for some benchmarks, with recent publication. The display-only events, reweightings and publication dates address this.
\item Post-event models are more capable, so excess scores extrapolate the pre-event mapping. The item-response model, rank-based scores and the growth of the effect over time address this.
\item The mix of models shifts toward reasoning models, and the controls are themselves targeted. A first stage specific to reasoning models, model and family fixed effects, and a capability measure built from never-indexed benchmarks address this.
\item Benchmark questions can leak into training data after publication. Contamination of this kind raises excess scores whether or not a benchmark is indexed. The timing of inclusion, the display-only events and the never-indexed benchmarks separate the response to the index from contamination that would happen anyway, but the design cannot tell deliberate targeting from contamination that inclusion itself induces.
\end{enumerate}

\paragraph{Estimand and inference.} The pooled coefficient $\beta$ weights each model--benchmark observation equally, so benchmarks and revisions with more scored models count more. Section~\ref{sec:inference} also reports the mean over the ten treated benchmark-revisions, the mean over revisions and a mean weighted by the index weight gained. Treatment varies only across ten benchmark-revisions, so clustering by developer does not by itself capture shocks common to a benchmark; we therefore also cluster by benchmark-revision and use randomisation inference and Conley--Taber intervals that treat benchmark-revisions as the units of treatment \citep{conleytaber2011}. The same-capability comparison (Section~\ref{sec:extrap}) serves as the primary descriptive estimate and the comparison with same-age placebo benchmarks (Section~\ref{sec:attention}) as the primary test of the causal interpretation; both were chosen in the course of the analysis.

\section{Main results}\label{sec:main}

\begin{figure}[t]\centering
\includegraphics[width=.82\linewidth]{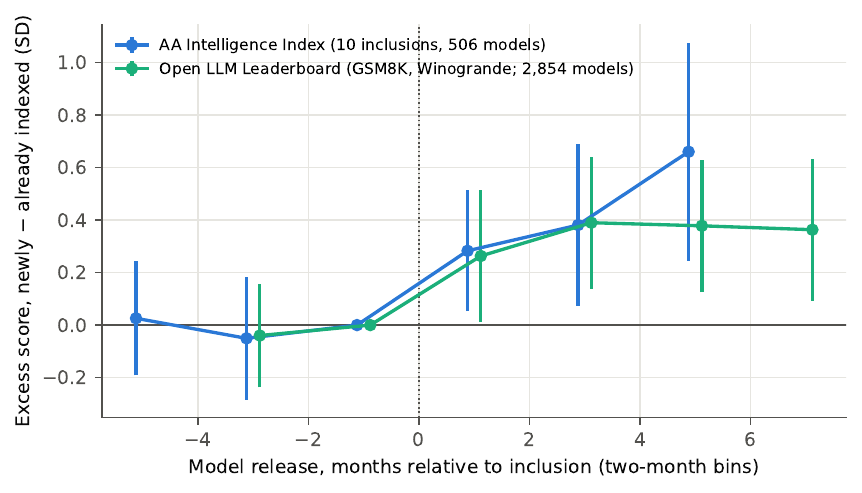}
\caption{Excess scores around index inclusion on two leaderboards. Coefficients on newly indexed $\times$ two-month release-date bins relative to the bin before inclusion, with 95\% confidence intervals clustered by developer (AA) or repository owner (Open LLM Leaderboard). AA: four events, ten benchmarks, 506 models. Open LLM Leaderboard: GSM8K and Winogrande added on 2023-11-09, 2,854 models.}\label{fig:core}
\end{figure}

\subsection{The excess score after inclusion}
Figure~\ref{fig:core} shows the central result. Before inclusion, excess scores on treated and control benchmarks move together: the two pre-event AA coefficients are 0.03 and $-0.05$ (joint $p=0.88$). After inclusion the gap opens and widens: 0.28, 0.38 and 0.66 in the three post-event bins (Appendix Figure~\ref{fig:es} shows the raw means). The pooled estimate is $0.378$ (Table~\ref{tab:did}). In raw units, the significant effects are $+5.9$ percentage points on IFBench, $+5.6$ on $\tau^3$-Banking, $+4.6$ on Terminal-Bench 2.1 and $+60$ Elo on GDPval-AA (Table~\ref{tab:bybench}; Appendix Figure~\ref{fig:bybench}). A regression with one treated $\times$ post term per benchmark in raw units, weighted by the exact index weights, gives the gain in index points: 1.26 points after the August 2025 revision (95\% interval $-0.06$ to 2.58) and 1.00 after the September 2025 revision (0.16 to 1.85). Among the top 20 models the median gap between adjacent ranks was 0.35 points, so these amounts correspond to 3.6 and 2.9 places in the ranking (Appendix Table~\ref{tab:inference}, Panel B).

\begin{table}[tbp]\centering\small
\caption{Excess scores after index inclusion: stacked difference-in-differences}\label{tab:did}
\begin{threeparttable}
\begin{tabular}{lccrrr}
\toprule
Sample / specification & $\hat\beta$ & SE & Obs. & Models & Labs \\
\midrule
\multicolumn{6}{l}{\emph{A. Main estimate and heterogeneity}} \\
All inclusion events & $0.378^{***}$ & $(0.079)$ & 7804 & 506 & 54 \\
External benchmarks only & $0.421^{***}$ & $(0.081)$ & 7085 & 506 & 54 \\
AA-built benchmarks only & $0.262^{**}$ & $(0.104)$ & 6284 & 506 & 54 \\
Agentic benchmarks & $0.443^{***}$ & $(0.103)$ & 6584 & 506 & 54 \\
Non-agentic benchmarks & $0.304^{***}$ & $(0.106)$ & 6785 & 506 & 54 \\
Ten largest labs & $0.305^{***}$ & $(0.073)$ & 4795 & 321 & 10 \\
Other labs & $0.475^{***}$ & $(0.130)$ & 3009 & 185 & 44 \\
Open-weights models & $0.303^{***}$ & $(0.098)$ & 4735 & 293 & 44 \\
Proprietary models & $0.454^{***}$ & $(0.140)$ & 3069 & 213 & 24 \\
\midrule
\multicolumn{6}{l}{\emph{B. Robustness and placebos}} \\
Quadratic ability control & $0.357^{***}$ & $(0.085)$ & 7804 & 506 & 54 \\
Window $\pm$3 months & $0.277^{***}$ & $(0.100)$ & 5159 & 452 & 52 \\
Cluster by model & $0.378^{***}$ & $(0.061)$ & 7804 & 506 & 54 \\
Drop AIME 2025 (replacement) & $0.394^{***}$ & $(0.079)$ & 7568 & 506 & 54 \\
Drop event 2025-08-05 & $0.325^{***}$ & $(0.089)$ & 5847 & 497 & 53 \\
Drop event 2025-09-04 & $0.419^{***}$ & $(0.072)$ & 6130 & 506 & 54 \\
Drop event 2026-01-07 & $0.483^{***}$ & $(0.094)$ & 5185 & 498 & 54 \\
Drop event 2026-06-16 & $0.303^{***}$ & $(0.106)$ & 6250 & 409 & 47 \\
Placebo: event moved 3 months earlier & $-0.058$ & $(0.114)$ & 3613 & 403 & 47 \\
\bottomrule
\end{tabular}
\begin{tablenotes}\footnotesize
\item \emph{Notes:} Coefficient on Treated $\times$ Post. Outcome: excess score in pre-event residual SD. Stack-by-benchmark and stack-by-post effects. Standard errors clustered by developer. ``Ten largest labs'': OpenAI, Anthropic, Google, xAI, Meta, DeepSeek, Alibaba, Moonshot, Z AI, MiniMax. The placebo moves each event three months earlier within the pre-period. \sym{*} $p<0.1$, \sym{**} $p<0.05$, \sym{***} $p<0.01$.
\end{tablenotes}
\end{threeparttable}
\end{table}

\begin{table}[t]\centering\small
\caption{Excess scores by benchmark}\label{tab:bybench}
\begin{threeparttable}
\begin{tabular}{llccrrr}
\toprule
Event & Benchmark & $\hat\beta$ (SD) & SE & Pre & Post & Effect (raw units) \\
\midrule
2025-08-05 & IFBench & $0.989^{***}$ & $(0.285)$ & 88 & 149 & +5.9 pp \\
2025-08-05 & AA-LCR$^{\dagger}$ & $0.256$ & $(0.229)$ & 79 & 140 & +4.2 pp \\
2025-08-05 & AIME 2025 & $0.279$ & $(0.175)$ & 87 & 149 & +3.5 pp \\
2025-09-04 & $\tau^2$-Bench Telecom & $0.281$ & $(0.208)$ & 111 & 116 & +4.0 pp \\
2025-09-04 & Terminal-Bench Hard & $0.175$ & $(0.171)$ & 110 & 117 & +1.1 pp \\
2026-01-07 & AA-Omniscience$^{\dagger}$ & $0.146$ & $(0.185)$ & 116 & 148 & +1.9 index pts \\
2026-01-07 & CritPt & $0.020$ & $(0.218)$ & 116 & 148 & +0.0 pp \\
2026-01-07 & GDPval-AA$^{\dagger}$ & $0.397^{**}$ & $(0.192)$ & 101 & 135 & +60.3 Elo \\
2026-06-16 & Terminal-Bench 2.1 & $0.540^{***}$ & $(0.133)$ & 81 & 94 & +4.6 pp \\
2026-06-16 & $\tau^3$-Banking & $1.021^{***}$ & $(0.375)$ & 62 & 92 & +5.6 pp \\
\bottomrule
\end{tabular}
\begin{tablenotes}\footnotesize
\item \emph{Notes:} Each row is a separate regression of one treated benchmark with its stack's controls. The raw-unit effect multiplies $\hat\beta$ by the pre-event residual SD of the untransformed score. $^{\dagger}$ AA-built. \sym{*} $p<0.1$, \sym{**} $p<0.05$, \sym{***} $p<0.01$.
\end{tablenotes}
\end{threeparttable}
\end{table}

\subsection{Inference with ten treated benchmark-revisions}\label{sec:inference}
The treatment varies across only ten benchmark-revisions. Clustering by developer protects against correlation among a developer's models but not against shocks common to a benchmark, such as a change in AA's harness. Table~\ref{tab:treatinf}, Panel A, treats benchmark-revisions as the units. Clustering by benchmark-revision (32 clusters, including the controls) raises the standard error from 0.08 to 0.11 (wild $p=0.003$). The mean over the ten benchmark-revisions is 0.41, and 0.39 in the same-capability comparison; the mean over revisions is 0.43 and the mean weighted by the index weight gained 0.42, so the choice of estimand matters little. For inference with few treated units we use the control benchmarks themselves. Treated as if it had entered the index, each control benchmark gives an estimate; over the 22 control benchmark-revisions their mean is $-0.02$ and their standard deviation 0.32 (0.20 in the same-capability comparison). A randomisation test that reassigns inclusion across all benchmarks of each revision gives $p=0.001$, and a Conley--Taber interval, which takes the error of the treated mean from the distribution of equally sized control means, is 0.28 to 0.58 (0.28 to 0.47 in the same-capability comparison). Dropping one treated benchmark at a time leaves 0.31 to 0.44 (0.30 to 0.45 in the same-capability comparison); IFBench and $\tau^3$-Banking matter most.

\paragraph{The ten units and what the tests assume.} Table~\ref{tab:units} lists the ten treated benchmark-revisions. All ten estimates are positive with the linear first stage and nine of ten in the same-capability comparison; IFBench and $\tau^3$-Banking are the largest, and the pooled estimate without either is 0.31 or 0.33. The randomisation test treats the newly indexed benchmarks of a revision as if they had been drawn at random from all its benchmarks; the Conley--Taber interval assumes that the controls' estimates represent how the treated benchmarks would have moved without inclusion. Both assumptions are strong, because AA chose the new benchmarks and they differ from the controls (Panel B): they had been public for 2 rather than 13 months, were more often agentic and were somewhat harder, although their pre-event trends are similar. Restricting exchangeability to comparable units leaves the result: within revision and format, within difficulty or domain classes, and within difficulty and format, the $p$-values are 0.001 to 0.02. Pairing each treated unit with the most similar control of its revision on age, pre-event score and pre-event trend gives a mean difference of 0.31 (sign-flip $p=0.016$; 0.33 and $p=0.006$ in the same-capability comparison). Matching cannot balance age: every control had been public longer than the treated benchmarks, so the role of benchmark age has to be assessed with the placebo comparison of Section~\ref{sec:attention}.

\begin{table}[t]\centering\small
\caption{The ten treated benchmark-revisions: estimates, balance and design-based inference}\label{tab:units}
\begin{minipage}{\linewidth}
\resizebox{\linewidth}{!}{\begin{tabular}{llcccccc}
\toprule
Revision & Benchmark & Linear & Same capability & Months public & Pre-event mean & Named by & Pooled without it \\
\midrule
\multicolumn{8}{l}{\emph{A. The ten treated benchmark-revisions (index weight gained in brackets)}} \\
2025-08-05 & IFBench [1/8] & $0.99$ $(0.28)$ & $0.90$ & 1.1 & 0.37 & 1 & $0.31$ \\
2025-08-05 & AA-LCR [1/8] & $0.26$ $(0.23)$ & $0.20$ & 0.0 & 0.25 & 0 & $0.36$ \\
2025-08-05 & AIME 2025 [1/8] & $0.28$ $(0.17)$ & $0.32$ & 5.9 & 0.41 & 15 & $0.39$ \\
2025-09-04 & $\tau^2$-Bench Telecom [1/10] & $0.28$ $(0.21)$ & $0.31$ & 2.8 & 0.31 & 4 & $0.42$ \\
2025-09-04 & Terminal-Bench Hard [1/10] & $0.17$ $(0.17)$ & $0.37$ & 3.5 & 0.09 & 0 & $0.42$ \\
2026-01-07 & AA-Omniscience [1/8] & $0.15$ $(0.18)$ & $0.41$ & 1.6 & -- & 0 & $0.41$ \\
2026-01-07 & CritPt [1/16] & $0.02$ $(0.22)$ & $-0.18$ & 3.3 & 0.01 & 0 & $0.44$ \\
2026-01-07 & GDPval-AA [1/6] & $0.40$ $(0.19)$ & $0.46$ & 3.4 & -- & 1 & $0.37$ \\
2026-06-16 & Terminal-Bench 2.1 [1/6] & $0.54$ $(0.13)$ & $0.13$ & 1.3 & 0.42 & 4 & $0.37$ \\
2026-06-16 & $\tau^3$-Banking [1/12] & $1.02$ $(0.37)$ & $0.99$ & 0.0 & 0.17 & 2 & $0.33$ \\
\multicolumn{2}{l}{Mean (Conley--Taber 95\% interval)} & $0.41$ [0.28, 0.58] & $0.39$ [0.28, 0.47] & & & & \\
\multicolumn{2}{l}{22 control benchmark-revisions as if indexed: mean (SD)} & $-0.02$ $(0.32)$ & $0.01$ $(0.20)$ & & & & \\
\midrule
\multicolumn{8}{l}{\emph{B. Balance: treated units, all controls, matched controls}} \\
\multicolumn{2}{l}{} & Treated & Controls & Matched & & & \\
\multicolumn{2}{l}{Months since publication} & 2.30 & 13.24 & 9.53 & & & \\
\multicolumn{2}{l}{Pre-event mean score (fraction-scale)} & 0.25 & 0.38 & 0.24 & & & \\
\multicolumn{2}{l}{Hard (pre-event mean < 30\%)} & 0.60 & 0.41 & 0.80 & & & \\
\multicolumn{2}{l}{Agentic / tool use} & 0.50 & 0.09 & 0.20 & & & \\
\multicolumn{2}{l}{AA-built (partly private)} & 0.30 & 0.14 & 0.10 & & & \\
\multicolumn{2}{l}{Pre-event trend (SD per month)} & 0.02 & 0.03 & 0.02 & & & \\
\midrule
\multicolumn{8}{l}{\emph{C. Randomisation inference: units exchangeable within}} \\
\multicolumn{2}{l}{} & Linear & Same capability & Strata & & & \\
\multicolumn{2}{l}{Revision (baseline)} & [$<$0.001] & [$<$0.001] & 4 & & & \\
\multicolumn{2}{l}{Revision $\times$ format} & [0.021] & [0.011] & 3 & & & \\
\multicolumn{2}{l}{Difficulty class} & [0.001] & [$<$0.001] & 2 & & & \\
\multicolumn{2}{l}{Domain class} & [0.001] & [$<$0.001] & 3 & & & \\
\multicolumn{2}{l}{Difficulty $\times$ format} & [0.016] & [0.003] & 4 & & & \\
\multicolumn{2}{l}{Matched pairs (sign-flip; estimate = mean difference)} & $0.31$ [0.016] & $0.33$ [0.006] & 10 & & & \\
\bottomrule
\end{tabular}}
\par\smallskip\footnotesize\emph{Notes:} Panel A: one regression per treated benchmark with its stack's controls; linear first stage with standard errors, and the same-capability comparison (ten pre-event capability bins, quadratic first stage fitted on the strongest half of pre-event models). Months public: from publication (first archived display for AA-built benchmarks) to inclusion. Pre-event mean: mean score of pre-event models (fraction-scale benchmarks). Named by: developers that had reported the benchmark in launch materials before inclusion. Pooled without it: pooled DiD dropping that benchmark. Controls as if indexed: each control benchmark residualised on the other controls of its stack. Panel B: matched controls pair each treated unit with the control of its revision closest on standardised age, pre-event logit score and pre-event trend. Panel C: randomisation $p$-values (20,000 draws) for the mean over the ten units when inclusion is reassigned within the given strata; format = agentic or tool-use versus single-turn; difficulty = pre-event mean below 30\%; domain = reasoning, coding and agentic, or knowledge and instruction following. Matched pairs: sign-flip test of the mean treated-minus-matched difference.
\end{minipage}
\end{table}

\paragraph{Time since inclusion.} Release dates are not development dates: a model released shortly after inclusion was mostly trained before it, and developers may also have anticipated a revision. The time between inclusion and release is therefore not a dose of exposure, but a response that takes time predicts a larger rise among models released longer after inclusion. That is what the data show: dropping models released within one, two and three months of inclusion gives 0.40, 0.43 and 0.53 (Table~\ref{tab:treatinf}, Panel B). Dropping the month before inclusion, when developers might have anticipated the revision, leaves 0.39. Training and post-training dates are not public, so this heterogeneity is supporting evidence only. Hugging Face repositories are created a median of five days before release, so they do not reveal when weights were fixed; the six open-weights models whose repositories predate inclusion by more than two weeks show no smaller effect, which says little given their number.

\begin{table}[t]\centering\small
\caption{Inference with ten treated benchmark-revisions, time to respond, and information in the gains}\label{tab:treatinf}
\begin{minipage}{\linewidth}
\resizebox{\linewidth}{!}{\begin{tabular}{lcc}
\toprule
 & Linear first stage & Same capability \\
\midrule
\multicolumn{3}{l}{\emph{A. Estimands and inference with ten treated benchmark-revisions}} \\
Pooled DiD, clusters = developers (54) & $0.38$ $(0.08)$ [$<$0.001] & $0.37$ $(0.07)$ [$<$0.001] \\
Pooled DiD, clusters = benchmark-revisions (32) & $0.38$ $(0.11)$ [0.003] & $0.37$ $(0.11)$ [0.005] \\
Mean over the ten benchmark-revisions, randomisation $p$ & $0.41$ $(0.07)$ [0.001] & $0.39$ $(0.06)$ [$<$0.001] \\
Mean over the four revisions & $0.43$ & $0.40$ \\
Weighted by the index weight gained & $0.42$ $(0.07)$ & $0.40$ $(0.06)$ \\
Control benchmarks treated as if indexed (mean of 22) & $-0.02$ $(0.07)$ & $0.01$ $(0.04)$ \\
Conley--Taber 95\% interval for the mean over benchmark-revisions & [0.28, 0.58] & [0.28, 0.47] \\
Leaving out one benchmark at a time (range) & 0.31 to 0.44 & 0.30 to 0.45 \\
\midrule
\multicolumn{3}{l}{\emph{B. Time to respond: models released soon after inclusion dropped}} \\
Released 1 or more months after inclusion & $0.40$ $(0.09)$ [$<$0.001] & $0.40$ $(0.08)$ [$<$0.001] \\
Released 2 or more months after inclusion & $0.43$ $(0.11)$ [$<$0.001] & $0.43$ $(0.10)$ [0.001] \\
Released 3 or more months after inclusion & $0.53$ $(0.11)$ [$<$0.001] & $0.50$ $(0.11)$ [0.003] \\
Month before inclusion dropped (anticipation) & $0.39$ $(0.08)$ [$<$0.001] & $0.40$ $(0.07)$ [$<$0.001] \\
Open weights, repository created $>$2 weeks before inclusion: additional effect & $0.36$ $(0.20)$ & $0.24$ $(0.09)$ \\
\midrule
\multicolumn{3}{l}{\emph{C. Excess score as a predictor of never-indexed capability (columns: slope before inclusion; change after)}} \\
Newly indexed benchmarks & $0.17$ $(0.05)$ & $0.02$ $(0.10)$ \\
Control benchmarks & $0.00$ $(0.03)$ & $-0.02$ $(0.04)$ \\
Models / developers & 214 / 12 & \\
\bottomrule
\end{tabular}}
\par\smallskip\footnotesize\emph{Notes:} Four main revisions. Same capability: ten pre-event capability bins and a quadratic first stage fitted on the strongest half of pre-event models (Table~\ref{tab:extrap}, Panel C). Panel A: benchmark-revisions are the ten newly indexed benchmarks of the four revisions and the 22 control benchmarks of the same stacks; each benchmark-revision estimate compares that benchmark with the stack's other controls. Randomisation test: within each revision the newly indexed set is redrawn from all of its benchmarks (20,000 draws). Conley--Taber: 95\% interval for the mean over the ten treated benchmark-revisions, the error distribution approximated by means of equally sized draws of control estimates within revisions. Panel B: models released between inclusion and the given lag dropped; the last row interacts treated $\times$ post with an indicator for open-weights models whose Hugging Face repository was created before inclusion and more than two weeks before release. Panel C: composite of Epoch AI's never-indexed evaluations, residualised on the stack's capability index among pre-event models, regressed on the model's excess score and its interaction with post; stack-by-benchmark and stack-by-post effects, linear first stage, five stacks including Terminal-Bench 4.0, standard errors are clustered by developer. Standard errors in parentheses; wild-cluster-bootstrap or randomisation $p$-values in brackets.
\end{minipage}
\end{table}

\subsection{Robustness}
Table~\ref{tab:honest} reports sensitivity to violations of parallel trends. Under the relative-magnitudes restriction, the average post-event effect stays positive unless post-event deviations exceed 1.65 times the largest change between adjacent pre-event bins; removing a linear pre-trend gives 0.47. Weighting each event equally gives 0.41 (SE 0.08). In two stacks, some controls had entered the index only five or six months earlier and may still have been adjusting, which would bias the estimate toward zero. Using only controls indexed for at least six months raises the estimate to 0.42, and the January 2026 stack from 0.18 to 0.32 (Table~\ref{tab:age}, Panel B). The growth of the effect over time is not a composition artefact: only three stacks reach the last bin, and on those three alone the post-event coefficients are 0.17, 0.29 and 0.60 (Panel C). Panels A and B of Table~\ref{tab:measure} address the first stage:
\begin{itemize}
\item A full-pipeline bootstrap raises the standard error to 0.133 (95\% interval 0.26--0.73).
\item A four-parameter logistic ability model with estimated floors and ceilings gives 0.43 (SE 0.07).
\end{itemize}
The estimate is also 0.44 with rank-based scores and 0.33 with one observation per base model (Appendix Table~\ref{tab:extra}). It ranges from 0.30 to 0.48 when one event is dropped at a time, and the placebo gives $-0.06$. AA's own re-scoring does not drive the result. Following every model's published score across snapshots, AA re-scores benchmarks in batches that move all models together; model-specific revisions affect 21\% of pre-event and 17\% of post-event models on newly indexed benchmarks, so they do not favour the later models, and using each model's first published score instead of a single reference vintage gives 0.37 (SE 0.06; Appendix Table~\ref{tab:drift}). Appendix Figure~\ref{fig:spec} collects 23 estimates of the inclusion effect and three placebos from this and later sections. Apart from the February 2025 revision, the inclusion estimates lie between 0.28 and 0.76; the placebos are discussed in Section~\ref{sec:general}.

\subsection{Models stronger than any before the event}\label{sec:extrap}
The first stage is fitted on pre-event models and applied to post-event models, which are stronger. If the mapping from capability to scores is not linear, the residuals of strong post-event models are biased. Before inclusion the mapping does bend, and in opposite directions for the two groups of benchmarks (Table~\ref{tab:extrap}, Panel A). Newly indexed benchmarks are hard: they discriminate mainly among strong models, and their slope on capability is 1.67 times steeper in the strongest half of pre-event models than in the weakest half (median over benchmarks). Control benchmarks approach their ceilings, and their slope flattens (0.68). A linear first stage therefore under-predicts strong models on newly indexed benchmarks and over-predicts them on controls, and both errors raise the estimate.

Three checks bound the problem. Adding a quadratic or cubic in capability gives 0.36 and 0.29, and dropping the post-event models stronger than any pre-event model gives 0.33 (Panel B). The direct remedy compares post-event models with pre-event models of the same capability: ten capability bins defined on the pre-event distribution, with bin-specific benchmark and post effects (Panel C). This gives 0.33 with the linear first stage, 0.24 with a first stage fitted on the strongest half of pre-event models, 0.37 when that first stage is quadratic, and 0.18 standard deviations of the score itself with no first stage at all. Fitted on the strongest half without bins, the linear first stage gives 0.04, but this is the same problem in reverse: extrapolated downward, a line fitted to the convex upper part of the curve lies below the weak models, which raises their pre-event residuals on newly indexed benchmarks. Finally, treating each control benchmark in turn as if it had entered the index gives a mean of $-0.02$ over 22 benchmark-events, against 0.41 for the ten newly indexed benchmarks; given the pre-event score level, which does not itself predict these estimates, the gap is 0.38 (SE 0.12; Panel D). Of the controls near their floor, HLE shows no spurious gain in any stack; CritPt in the June 2026 stack does (0.59).

The rise therefore survives comparisons among models of the same capability, but the linear first stage overstates it somewhat: across these specifications it lies between 0.24 and 0.37. By stack, the August and September 2025 and June 2026 revisions are positive in every binned specification; the January 2026 revision is not robust ($-0.11$ to 0.23). We take the comparison with ten capability bins and a quadratic first stage fitted on the strongest half of pre-event models as the primary same-capability specification; it was chosen after observing the bend in the first stage.

\begin{table}[t]\centering\small
\caption{Capability out of range: first-stage specification and same-capability comparisons}\label{tab:extrap}
\begin{minipage}{\linewidth}
\resizebox{\linewidth}{!}{\begin{tabular}{lcccc}
\toprule
Specification & Estimate & SE & Wild $p$ & Post models \\
\midrule
\multicolumn{5}{l}{\emph{A. Slope of scores on capability before inclusion: strongest half / weakest half of models (median)}} \\
Newly indexed benchmarks & 1.67 & & & 10 benchmark-events \\
Control benchmarks & 0.68 & & & 22 benchmark-events \\
\midrule
\multicolumn{5}{l}{\emph{B. First stage on all pre-event models}} \\
Linear (baseline) & $0.38$ & $(0.08)$ & [$<$0.001] & 392 \\
Quadratic in capability & $0.36$ & $(0.08)$ & [$<$0.001] & 392 \\
Cubic in capability & $0.29$ & $(0.08)$ & [$<$0.001] & 392 \\
Post-event models within the pre-event capability range & $0.33$ & $(0.08)$ & [$<$0.001] & 364 \\
Post-event models below the 90th pre-event percentile & $0.28$ & $(0.09)$ & [0.002] & 264 \\
\midrule
\multicolumn{5}{l}{\emph{C. Models of the same capability: ten pre-event capability bins, common support}} \\
Linear first stage & $0.33$ & $(0.07)$ & [$<$0.001] & 364 \\
Linear first stage on the strongest half & $0.24$ & $(0.05)$ & [$<$0.001] & 364 \\
Quadratic first stage on the strongest half & $0.37$ & $(0.07)$ & [$<$0.001] & 364 \\
No first stage (standardised score)$^{a}$ & $0.18$ & $(0.05)$ & [$<$0.001] & 364 \\
\quad memo: strongest-half linear fit, no bins$^{b}$ & $0.04$ & $(0.08)$ & [0.627] & 392 \\
\midrule
\multicolumn{5}{l}{\emph{D. Control benchmarks treated as if newly indexed, one at a time}} \\
Mean estimate: newly indexed / pseudo-treated & $0.41$ / $-0.02$ & & & 10 / 22 benchmarks \\
Newly indexed minus pseudo-treated, given pre-event level$^{c}$ & $0.38$ & $(0.12)$ & & \\
Pre-event level (logit of mean score)$^{c}$ & $-0.03$ & $(0.06)$ & & \\
\bottomrule
\end{tabular}}
\par\smallskip\footnotesize\emph{Notes:} Four main revisions; outcome in pre-event residual SD unless noted; stack-by-benchmark and stack-by-post effects; standard errors are clustered by developer; wild-cluster-bootstrap $p$-values. Capability is the mean of the stack's standardised control scores. Panel A: slope of the logit score on capability among pre-event models, strongest half over weakest half. Panel C: ten bins at the deciles of pre-event capability, post-event models outside the pre-event range dropped; effects are stack $\times$ benchmark $\times$ bin and stack $\times$ post $\times$ bin. $^{a}$ Standardised logit score, in pre-event SD of the score rather than of the residual. $^{b}$ The line fitted to the strongest half is extrapolated to the weakest half. $^{c}$ Weighted least squares over benchmark-level estimates (weights $1/\text{SE}^2$, robust SE); fraction-scale benchmarks only.
\end{minipage}
\end{table}

\subsection{Models, families, reasoning and capability measured elsewhere}\label{sec:reason}
Four features of the counterfactual deserve separate checks (Table~\ref{tab:reason} and Appendix Table~\ref{tab:inference}).

\paragraph{Within models and families.} Anything that raises a model's scores on all benchmarks---a larger reasoning budget, a new generation, a better scaffold---could raise excess scores if it affects treated benchmarks more than the first stage predicts. Adding model $\times$ stack fixed effects compares the newly indexed benchmarks with the controls within each model and leaves the estimate at 0.38 (SE 0.08). Adding family $\times$ stack $\times$ benchmark effects holds fixed each family's own gap between a benchmark and the controls, so the estimate compares post-event with pre-event models of the same family (developer and model line, such as OpenAI's GPT or Alibaba's Qwen): 0.35 (SE 0.05), identified by 30 families with models on both sides of an event. Shifts that raise all of a model's scores by the same amount are therefore not the source of the response. The archive does not record the tokens each model used in AA's evaluations, so a larger reasoning budget that raises newly indexed benchmarks more than the controls is not ruled out.

\paragraph{Reasoning models.} The share of reasoning models among releases rose within every stack, from 0.43 to 0.57 around the August 2025 event and from 0.78 to 0.93 around the June 2026 event. If reasoning models score higher on the newly indexed benchmarks, many of them agentic, than their control scores predict, the rising share alone would produce an excess score. Giving reasoning models their own intercept and slope in the first stage, fitted on pre-event models, leaves the estimate at 0.34 (SE 0.09). The response is confined to reasoning models, however: 0.53 among them and $-0.01$ among non-reasoning models. Two readings fit this pattern. Reasoning models are where developers concentrate post-training with reinforcement learning on verifiable tasks, the cheapest channel for targeting a benchmark, while non-reasoning releases in 2025--26 are mostly smaller or older lines. Alternatively, successive generations of reasoning models may improve on agentic tasks faster than on the controls for reasons unrelated to the index, a trend that the pre-event first stage cannot absorb. Three facts favour the first reading (Table~\ref{tab:reason}, Panel C). Among reasoning models the response is as large on non-agentic benchmarks (0.56) as on agentic ones (0.48), so it is not specific to agentic skill. Among reasoning models, the evaluations that AA displayed but never indexed show no response ($-0.09$, SE 0.15). And the June 2024 revision, before reasoning models existed, shows a strong response among non-reasoning models (Appendix~\ref{app:early}). A trend in reasoning models' skills cannot be excluded, but it would have to favour exactly the benchmarks that entered the index and bypass those that were only displayed.

\paragraph{Test-time compute.} Reasoning models may simply think longer, and longer reasoning may help hard, multi-step new benchmarks more than saturated controls. AA's archive reports the cost of running its index per task only from October 2026, for 59 models; divided by the output price, it approximates output tokens per task. On the 40 models in the stacks with this measure---each post-event in some revision, 11 also pre-event in a later one, so that the comparison rests almost entirely on the June 2026 revision (9 pre-event and 29 post-event models)---newly indexed benchmarks appear to reward verbosity more (treated $\times$ log tokens 0.21, SE 0.14; 0.20, SE 0.06, in the same-capability comparison), but adding log tokens and its interactions with treated and with post leaves the inclusion estimate almost unchanged (1.15 against 1.18; 0.78 against 0.87 in the same-capability comparison; Appendix Table~\ref{tab:compute}). The measure is taken after the events and covers mostly recent models, so it cannot track whether verbosity grew around inclusion; it limits but does not exclude a role for test-time compute.

\paragraph{Capability measured on never-indexed benchmarks.} The controls are indexed benchmarks, which developers also target. Epoch AI runs its own evaluations that no index rewards: FrontierMath \citep{glazer2024}, Chess Puzzles, SimpleQA Verified, Mystery Game Puzzles, ARC-AGI-2 \citep{chollet2025} and WeirdML. We measure general capability as the mean of these standardised scores and residualise newly indexed and continuing AA benchmarks on it. Epoch covers few models before 2026, so only the June and September 2026 events can be estimated, on 65 base models from 12 developers. The pooled estimate is 0.76 (SE 0.19; wild $p=0.002$). On the same models, AA's controls give 1.07 and 0.64 for the two events, against 0.84 and 0.56 with the never-indexed measure. At least for the 2026 events, the response is not an artefact of measuring capability with targeted benchmarks.

\begin{table}[t]\centering\small
\caption{Reasoning models and general capability measured on never-indexed benchmarks}\label{tab:reason}
\begin{threeparttable}
\begin{tabular}{lcccc}
\toprule
Specification & $\hat\beta$ & SE & Wild $p$ & Models / clusters \\
\midrule
\multicolumn{5}{l}{\emph{A. Reasoning models}} \\
Main estimate (reference) & $0.378^{***}$ & $(0.079)$ & 0.000 & 506 / 54 \\
First stage with reasoning intercept and slope & $0.343^{***}$ & $(0.089)$ & 0.001 & 506 / 54 \\
\quad reasoning models only & $0.525^{***}$ & $(0.097)$ & 0.000 & 316 / 51 \\
\quad non-reasoning models only & $-0.014$ & $(0.108)$ & 0.906 & 190 / 30 \\
\quad additional effect for reasoning models (pooled) & $0.576^{***}$ & $(0.092)$ & 0.000 & 506 / 54 \\
\midrule
\multicolumn{5}{l}{\emph{B. General capability measured on never-indexed benchmarks (Epoch AI)}} \\
June 2026 stack & $0.839^{***}$ & $(0.229)$ &  & 53 / 11 \\
\quad same models, AA controls & $1.066^{***}$ & $(0.293)$ &  & 51 / 11 \\
September 2026 stack (Terminal-Bench 4.0) & $0.562^{**}$ & $(0.257)$ &  & 37 / 11 \\
\quad same models, AA controls & $0.638$ & $(0.399)$ &  & 37 / 11 \\
2026 stacks pooled & $0.764^{***}$ & $(0.186)$ & 0.002 & 65 / 12 \\
\midrule
\multicolumn{5}{l}{\emph{C. By benchmark type (reasoning-specific first stage)}} \\
Reasoning models, agentic benchmarks & $0.483^{***}$ & $(0.126)$ & 0.001 & 314 / 51 \\
Reasoning models, non-agentic benchmarks & $0.556^{***}$ & $(0.132)$ & 0.001 & 226 / 42 \\
Non-reasoning models, agentic benchmarks & $0.122$ & $(0.178)$ & 0.517 & 183 / 29 \\
Non-reasoning models, non-agentic benchmarks & $-0.109$ & $(0.110)$ & 0.380 & 183 / 29 \\
Reasoning models, displayed but never indexed & $-0.094$ & $(0.152)$ & 0.549 & 312 / 51 \\
\bottomrule
\end{tabular}
\begin{tablenotes}\footnotesize
\item \emph{Notes:} Panel A: the first stage adds a reasoning indicator and its interaction with the mean of the controls, fitted on pre-event models; the subsample rows use that first stage. Panel B: base models matched to Epoch AI; general capability is the mean of standardised logit scores on FrontierMath (Tiers 1--3), Chess Puzzles, SimpleQA Verified, Mystery Game Puzzles, ARC-AGI-2 and WeirdML, requiring at least two; outcomes are the newly indexed benchmarks and the AA controls of each stack, residualised on that composite. The January 2026 stack has only ten pre-event models with Epoch scores. Panel C: agentic benchmarks are $\tau^2$-Bench, Terminal-Bench Hard and 2.1, $\tau^3$-Banking and GDPval-AA; the last row pools MMMU-Pro and ITBench, displayed but never indexed, among reasoning models. Wild-cluster-bootstrap $p$-values with 1,999 replications. \sym{*} $p<0.1$, \sym{**} $p<0.05$, \sym{***} $p<0.01$.
\end{tablenotes}
\end{threeparttable}
\end{table}

\begin{table}[t]\centering\small
\caption{Sensitivity to violations of parallel trends and to stack weights}\label{tab:honest}
\begin{threeparttable}
\begin{tabular}{llccc}
\toprule
Leaderboard & Restriction & $\bar M$ & Average post effect & 95\% bounds \\
\midrule
AA & relative magnitudes & 0.00 & 0.44 & [0.25, 0.63] \\
AA & relative magnitudes & 1.00 & 0.44 & [0.10, 0.78] \\
AA & relative magnitudes & 2.00 & 0.44 & [-0.05, 0.94] \\
AA & breakdown value of $\bar M$ & 1.65 & & \\
AA & linear pre-trend removed & & 0.47 & [0.28, 0.66] \\
Open LLM & relative magnitudes & 0.00 & 0.35 & [0.22, 0.48] \\
Open LLM & relative magnitudes & 1.00 & 0.35 & [0.12, 0.58] \\
Open LLM & relative magnitudes & 2.00 & 0.35 & [0.02, 0.68] \\
Open LLM & breakdown value of $\bar M$ & 2.21 & & \\
Open LLM & linear pre-trend removed & & 0.25 & [0.12, 0.38] \\
\midrule
AA & equal weight per event stack & & 0.41 & SE 0.08 \\
\bottomrule
\end{tabular}
\begin{tablenotes}\footnotesize
\item \emph{Notes:} Relative-magnitudes bounds in the spirit of \citet{rambachan2023}: post-event deviations may change between adjacent bins by at most $\bar M$ times the largest change between adjacent pre-event bins. Bounds widen the 95\% interval of the average post-event coefficient by the maximal bias; covariances between bin coefficients are ignored. The breakdown value is the $\bar M$ at which the lower bound reaches zero.
\end{tablenotes}
\end{threeparttable}
\end{table}

\begin{table}[t]\centering\small
\caption{Measurement: bootstrap, ceiling-aware ability model, display without weight}\label{tab:measure}
\begin{threeparttable}
\begin{tabular}{lccl}
\toprule
Specification & Estimate & SE & Note \\
\midrule
\multicolumn{4}{l}{\emph{A. Inference: full-pipeline cluster bootstrap (199 draws of developers)}} \\
Main inclusion estimate & $0.378$ & $(0.133)$ & clustered SE 0.079; 95\% CI [0.26, 0.73] \\
\midrule
\multicolumn{4}{l}{\emph{B. Four-parameter logistic ability model (estimated floors and ceilings)}} \\
Inclusion (four main events) & $0.428^{***}$ & $(0.074)$ &  \\
Removal (Vals) vs.\ AA controls & $-0.496^{***}$ & $(0.170)$ & logit-linear: $-0.96$ \\
Removal (Vals) vs.\ Vals GPQA & $-0.004$ & $(0.297)$ & logit-linear: $-1.21$ \\
\midrule
\multicolumn{4}{l}{\emph{C. Visibility without weight: evaluations displayed by AA but never indexed}} \\
MMMU-Pro (displayed 2025-08-06) & $-0.128$ & $(0.292)$ & 25 pre, 70 post models \\
ITBench (displayed 2026-05-28) & $0.311$ & $(0.302)$ & 23 pre, 12 post models \\
Pooled display effect & $0.007$ & $(0.197)$ & 48 pre, 82 post models \\
Display $-$ inclusion (joint model) & $-0.371^{**}$ & $(0.187)$ &  \\
\bottomrule
\end{tabular}
\begin{tablenotes}\footnotesize
\item \emph{Notes:} Panel A resamples developers and reruns the pipeline. Panel B uses a four-parameter logistic item-response first stage fitted on pre-event models. Panel C treats the first date AA displays an evaluation that never enters the index as the event; APEX-Agents, AA Analyst Agent and multilingual LCR have too few pre-display models. \sym{*} $p<0.1$, \sym{**} $p<0.05$, \sym{***} $p<0.01$.
\end{tablenotes}
\end{threeparttable}
\end{table}

\section{Is the response general?}\label{sec:general}

\subsection{Old benchmarks on a second leaderboard}\label{app:openllm}
The cleanest check on novelty comes from a leaderboard whose added benchmarks were years old, so that inclusion did not coincide with a benchmark being new.
The Hugging Face Open LLM Leaderboard ranked open-weights models by the average of benchmarks Hugging Face ran itself. Its update of 2023-11-09 added GSM8K \citep{cobbe2021} and Winogrande \citep{sakaguchi2020} to ARC \citep{clark2018}, HellaSwag \citep{zellers2019}, MMLU \citep{hendrycks2021} and TruthfulQA \citep{lin2022}, and existing models were re-evaluated. The setting differs from AA in useful ways. The models are mostly community fine-tunes, there are thousands of them, and the added benchmarks had been public for years.

With the same estimator, submission date as the time variable and clusters by repository owner, the excess score after inclusion is 0.381 (SE 0.118; Table~\ref{tab:replication}). The event study is flat before the update ($-0.04$; pre-trend $p=0.69$) and stable afterwards (0.26--0.39), and the bounds analysis breaks down only at $\bar M=2.21$. The response appears in fine-tuned (0.37) and chat models (0.80) but not in pretrained base models ($-0.11$), whose builders are less likely to choose training data with the leaderboard in view. It is concentrated in GSM8K ($+1.09$), which has a public training split, while Winogrande moves the other way ($-0.33$). Inclusion therefore does not raise every added benchmark mechanically; the gain appears where targeted data are cheap. Part of the GSM8K gain may reflect a wave of openly released math instruction data in the same months.

\begin{table}[t]\centering\small
\caption{Replication: a second leaderboard and a held-out AA event}\label{tab:replication}
\begin{threeparttable}
\begin{tabular}{lccrr}
\toprule
Sample & $\hat\beta$ (SD) & SE & Models & Clusters \\
\midrule
\multicolumn{5}{l}{\emph{A. Open LLM Leaderboard v1, benchmarks added on 2023-11-09}} \\
All models (added: GSM8K, Winogrande) & $0.381^{***}$ & $(0.118)$ & 2854 & 482 \\
\quad GSM8K only & $1.094^{***}$ & $(0.121)$ & 2854 & 482 \\
\quad Winogrande only & $-0.331^{**}$ & $(0.135)$ & 2854 & 482 \\
\quad Fine-tuned models & $0.373^{***}$ & $(0.088)$ & 1682 & 359 \\
\quad Chat models & $0.804^{***}$ & $(0.227)$ & 535 & 144 \\
\quad Pretrained base models & $-0.112$ & $(0.246)$ & 131 & 46 \\
\quad Window $\pm$3 months & $0.288^{**}$ & $(0.122)$ & 1419 & 294 \\
\quad Placebo: event one month earlier & $0.046$ & $(0.107)$ & 652 & 130 \\
\midrule
\multicolumn{5}{l}{\emph{B. Held-out AA event: Terminal-Bench 4.0 (2026-09-08)}} \\
Terminal-Bench 4.0 (held out) & $0.402^{**}$ & $(0.185)$ & 94+52 & 32 \\
\bottomrule
\end{tabular}
\begin{tablenotes}\footnotesize
\item \emph{Notes:} Same estimator as Table~\ref{tab:did}. Panel A: Open LLM Leaderboard v1 archive; window 2023-07-19 to 2024-06-26; clusters are repository owners. Panel B: pre+post treated-benchmark models; standard errors are clustered by developer. \sym{*} $p<0.1$, \sym{**} $p<0.05$, \sym{***} $p<0.01$.
\end{tablenotes}
\end{threeparttable}
\end{table}

\subsection{An independent evaluator's harness}
If developers optimised for AA's prompts and tooling rather than for the benchmark, an independent evaluator's run of the same benchmark would not show the effect. Vals.ai runs Terminal-Bench 2.1 and 4.0 with its own harness. On models scored by both evaluators, the Terminal-Bench 2.1 inclusion effect is 0.88 (SE 0.38) with Vals' harness and 0.91 (SE 0.30) with AA's; for Terminal-Bench 4.0 it is 1.15 and 1.29 (Table~\ref{tab:vals}, Panel B). Because Vals runs its own prompts and scaffolding, the gain reflects performance on the task itself rather than adaptation to AA's particular evaluation harness.

\subsection{A held-out event}
Terminal-Bench 4.0 entered the index on 2026-09-08, after the main specification was fixed. With HLE, AA-LCR, AA-Omniscience and CritPt as controls and a window ending when version 5.0 removed HLE and AA-LCR, the excess score is 0.40 (SE 0.18; 94 pre-event and 52 post-event models).

\subsection{Industry-wide waves}\label{sec:waves}
The February 2025 revision shows that a class of benchmarks can drift by half a standard deviation or more relative to another when the industry's training focus shifts: its controls, GPQA and MATH-500, sat at the centre of the 2024--25 wave of reinforcement learning on mathematics and science (Appendix~\ref{app:early}). The 2025--26 wave of agentic post-training could likewise lift the agentic benchmarks AA added, with no role for the index. Two comparisons speak to this. Comparing newly indexed benchmarks only with controls of the same domain class---reasoning, coding and agentic, or knowledge and instruction following---with stack $\times$ domain $\times$ post effects gives 0.43 (SE 0.10; 0.39 in the same-capability comparison; Appendix Table~\ref{tab:compute}). And among reasoning models the response is as large on non-agentic benchmarks (0.56) as on agentic ones (0.48; Section~\ref{sec:reason}). A wave confined to agentic tasks would produce neither pattern. A wave specific to the newly indexed tests themselves, narrower than these classes, cannot be excluded; Section~\ref{sec:attention} shows one agentic benchmark that rises without any index weight.

\subsection{Age-matched placebo inclusions}
 A more direct test compares young benchmarks that no AA index rewards. Vals.ai runs many benchmarks of its own that never entered the AA index. For each one launched between January 2025 and June 2026 (launch dated by its first Vals run), we place a placebo event a fixed number of months after launch and estimate the same model, with the Vals score residualised on AA benchmarks that stayed in the index throughout the window (Table~\ref{tab:placebo}). Few models were scored early enough to support a placebo three months after launch, the median age at which AA indexed its benchmarks. One month after launch, the placebo rise is 0.83 over eight benchmarks, but most of it comes from SWE-bench \citep{jimenez2024}, which developers report in their own launch announcements and therefore target outside AA; without it the rise is 0.42 (SE 0.26; wild $p=0.14$). Six months after launch it is $-0.08$ (SE 0.14). Young benchmarks thus tend to improve faster than the controls soon after launch, by an amount that is imprecise but not small relative to the inclusion effect. Vals publishes composite indices of its own, so some of these benchmarks are rewarded elsewhere, which would push the placebo up. Estimating the inclusion effect and the placebo jointly makes the comparison explicit (Table~\ref{tab:indexplacebo}). At the base-model level, the four main revisions give 0.30 and the one-month placebo 0.42; the difference is $-0.12$ (wild $p=0.67$), with a 95\% interval of $-0.62$ to $0.39$. The interval contains zero and also the whole inclusion effect: the data are consistent both with a rise that is entirely novelty and with one that is entirely a response to the index. Matching the calendar period (the 2026 revisions) or the age of the benchmark (AA benchmarks at most two months old at inclusion) gives differences of $-0.04$, with intervals of similar width (for the age-matched comparison, $-0.52$ to $0.45$). Two comparisons favour a response to the index: against the six-month placebo the difference is 0.38 (wild $p=0.04$), and on the 89 models that both evaluators cover the inclusion effect is 1.08 against 0.42 (difference 0.66, wild $p=0.02$, 17 clusters). The comparisons that are matched on age and period show no difference, and those that show one are less well matched or rest on few clusters. On these comparisons alone, the data do not separate a response to the index from the early progress of new benchmarks. The next subsection asks where that early progress comes from.

\begin{table}[t]\centering\small
\caption{Inclusion effect and age-matched placebo, estimated jointly}\label{tab:indexplacebo}
\begin{threeparttable}
\begin{tabular}{lccc}
\toprule
Comparison & AA inclusion & Placebo & Difference (wild $p$) \\
\midrule
Four main revisions; one-month placebo & $0.30^{***}$ $(0.07)$ & $0.42^{*}$ $(0.25)$ & $-0.12$ $(0.26)$ [0.67] \\
\quad placebo including SWE-bench & $0.30^{***}$ $(0.07)$ & $0.83^{***}$ $(0.27)$ & $-0.52$ $(0.28)$ [0.11] \\
2026 revisions only (same calendar period) & $0.38^{***}$ $(0.11)$ & $0.42^{*}$ $(0.25)$ & $-0.04$ $(0.25)$ [0.86] \\
AA benchmarks at most two months old & $0.38^{***}$ $(0.09)$ & $0.42^{*}$ $(0.25)$ & $-0.04$ $(0.25)$ [0.91] \\
Models in the Vals sample only & $1.08^{***}$ $(0.25)$ & $0.42$ $(0.26)$ & $0.66$ $(0.27)$ [0.02] \\
Four main revisions; six-month placebo & $0.30^{***}$ $(0.07)$ & $-0.08$ $(0.14)$ & $0.38$ $(0.16)$ [0.04] \\
\bottomrule
\end{tabular}
\begin{tablenotes}\footnotesize
\item \emph{Notes:} One regression per row stacking AA inclusion events (base-model level) and placebo events on young Vals benchmarks that no AA index rewards (Table~\ref{tab:placebo}), with stack $\times$ benchmark and stack $\times$ post effects. ``Difference'' is the coefficient on treated $\times$ post $\times$ indexed, with its wild-cluster-bootstrap $p$-value (1,999 replications) in brackets. Clusters are developers, shared across both sets of events. The placebo excludes SWE-bench except where stated. \sym{*} $p<0.1$, \sym{**} $p<0.05$, \sym{***} $p<0.01$ for the two effects.
\end{tablenotes}
\end{threeparttable}
\end{table}

\begin{table}[t]\centering\small
\caption{Age-matched placebo inclusions: young benchmarks that no AA index rewards}\label{tab:placebo}
\begin{threeparttable}
\begin{tabular}{llccc}
\toprule
Benchmark & Launch & $\hat\beta$ (SE) & Pre / post & Wild $p$ \\
\midrule
\multicolumn{5}{l}{\emph{A. Placebo event one month after launch}} \\
CaseLaw v2 & 2026-02-24 & $0.40$ $(1.32)$ & 21 / 10 & \\
Code Migration & 2026-06-09 & $-0.13$ $(0.44)$ & 28 / 20 & \\
EMB & 2026-06-21 & $0.02$ $(0.44)$ & 30 / 15 & \\
Finance Agent v2 & 2026-05-06 & $0.75^{**}$ $(0.32)$ & 23 / 24 & \\
Harvey Legal Agent v1 & 2026-06-05 & $0.62$ $(0.42)$ & 26 / 21 & \\
Legal Research Bench & 2026-06-04 & $0.33$ $(0.46)$ & 25 / 21 & \\
ProgramBench & 2026-05-14 & $0.92^{**}$ $(0.44)$ & 18 / 22 & \\
SWE-bench & 2026-04-04 & $2.88^{***}$ $(0.90)$ & 32 / 28 & \\
\quad Pooled (8 benchmarks) & & $0.83^{***}$ $(0.28)$ & 50 / 40 & 0.015 \\
\quad Pooled, excluding SWE-bench (7 benchmarks) & & $0.42$ $(0.26)$ & 46 / 34 & 0.143 \\
\midrule
\multicolumn{5}{l}{\emph{B. Placebo event six months after launch}} \\
CorpFin v2 & 2025-11-17 & $0.12$ $(0.27)$ & 30 / 23 & \\
MedCode & 2025-11-03 & $-0.33^{*}$ $(0.18)$ & 25 / 28 & \\
MedScribe & 2025-11-15 & $0.46^{*}$ $(0.26)$ & 24 / 28 & \\
MMMU Pro (Vals) & 2025-11-13 & $-0.76$ $(0.46)$ & 21 / 19 & \\
TaxEval v2 & 2025-09-20 & $0.00$ $(0.31)$ & 22 / 38 & \\
\quad Pooled (5 benchmarks) & & $-0.08$ $(0.14)$ & 34 / 39 & 0.571 \\
\bottomrule
\end{tabular}
\begin{tablenotes}\footnotesize
\item \emph{Notes:} Vals.ai benchmarks that were never in the AA index, launched between 2025-01 and 2026-06 (launch: first Vals run date), with at least 15 pre-event and 8 post-event models. Placebo event at launch plus one or six months; the Vals score is residualised on AA benchmarks that were in the index throughout the window, as in the main design. Vals models matched to AA base models by name. Standard errors are clustered by developer. Benchmarks without enough models at a given offset are omitted. \sym{*} $p<0.1$, \sym{**} $p<0.05$, \sym{***} $p<0.01$.
\end{tablenotes}
\end{threeparttable}
\end{table}

\subsection{Novelty or developer attention?}\label{sec:attention}
The placebo treats every young benchmark alike. But a young benchmark can improve quickly for two different reasons. It can mature mechanically: easy items are solved first, harnesses and prompts are fixed, and early scores are noisy. Or developers can turn their attention to it, reporting it at launch and optimising for it, much as they might for a benchmark the index rewards. Only the first is a confound that an inclusion design must net out; the second is the same kind of response the paper is looking for, triggered by something other than the index.

\paragraph{Learning curves.} We extend the placebo to every young benchmark that no index rewards and for which a launch date and enough scored models are available: Vals' own benchmarks (first run date), Epoch AI's evaluations (release date from Epoch's benchmark metadata, scores in fractions) and evaluations that AA displays but never indexed. Of 62 candidates, 21 support at least one placebo event with 15 pre-event and 8 post-event models (12 Vals, 9 Epoch AI; 35 events). APEX-Agents, which Epoch AI runs and AA also displays, is counted once. The candidate list follows mechanical rules, and the thresholds were set before the learning curves were estimated; a relaxed threshold added afterwards changes little. Appendix Table~\ref{tab:placebocov} reports, for each age, the number of placebo benchmarks, developers and models. We place placebo events 1, 2, 3, 4, 6, 9 and 12 months after launch and estimate the same stacked model, with scores residualised on AA benchmarks that stayed in the index throughout the window and all AA base models kept. For each placebo event we record whether any developer had named the benchmark in its launch materials before the event (Appendix~\ref{app:launch}).

Over all never-indexed benchmarks, excess scores rise by 0.12 one month and 0.29 two months after launch (Table~\ref{tab:learning}, Panel A), as in the Vals-only placebo. The rise comes entirely from benchmarks that developers already report. For benchmarks that no developer had named, the learning curve shows no rise: $-0.11$, $-0.08$, $-0.27$, 0.11 and $-0.40$ at one, two, four, six and nine months, none significant (Figure~\ref{fig:launch}, Panel B). Mechanical maturation therefore appears small, although, as shown below, the flat never-named curve rests largely on two FrontierMath tiers; what looks like novelty is concentrated where developers are paying attention. Not being named in launch materials measures observable attention only: developers may work on benchmarks they do not report.

\paragraph{Inclusion net of the same-age placebo.} We then estimate the inclusion effect and the placebo jointly, assigning to each AA benchmark the placebo coefficient at its age at inclusion (Panel B). Against never-named placebo benchmarks, the four main revisions give 0.40 (SE 0.19; wild $p=0.06$). Adding the held-out Terminal-Bench 4.0 event leaves 0.40, adding version 5.0 (HLE Diamond, CritPt v2 and Terminal-Bench Science, scored on AA's leaderboard as of 2026-11-18) gives 0.38, and adding the June 2024 revision gives 0.33 (wild $p=0.08$). Relaxing the sample thresholds to 10 pre-event and 5 post-event models per placebo benchmark changes none of these by more than 0.01, with $p$-values between 0.03 and 0.08. Only adding the February 2025 revision, whose two controls had themselves entered the index eight months earlier (Appendix~\ref{app:early}), lowers the estimate to 0.14 (wild $p=0.35$). Against all never-indexed benchmarks, including those developers report, the net effect is 0.11 (wild $p=0.44$), in line with Table~\ref{tab:indexplacebo}. Placebo benchmarks also differ from AA's in domain: many are professional tests of law, finance and medicine with no counterpart among AA's inclusions. Matching on domain class and age at once leaves only 2 of the ten AA benchmarks with a never-named placebo of the same class and age, too few to estimate. Dropping the professional-domain placebos instead, the inclusion effect net of never-named placebo benchmarks of the same age is 0.59 (SE 0.18; wild $p=0.02$) for the four main revisions and 0.53 (wild $p=0.05$) with the held-out, June 2024 and version 5.0 revisions, with the placebo now resting on 10 benchmarks; against all never-indexed benchmarks outside the professional domains it is 0.22 (wild $p=0.29$). FrontierMath, on which most models score near zero, drives the never-named result: dropping its Tier 4 as well gives 0.40 (wild $p=0.07$), and dropping both tiers 0.17 (wild $p=0.53$; Table~\ref{tab:learning}, Panel B).

\paragraph{The placebo benchmarks one by one.} Table~\ref{tab:placebolist} lists the 21 placebo benchmarks with their own placebo jumps. The never-named group is not a set of neglected tests that stay flat. Outside the professional domains it contains seven benchmarks: the agentic APEX-Agents rises by 0.93, FrontierCode by 0.18, Code Migration, Chess Puzzles and WeirdML barely move or fall, and the two FrontierMath tiers fall by 0.58 and 0.93. The flat never-named curve is therefore an average of an agentic benchmark that rises without any index weight and frontier-mathematics benchmarks that fall. Most models score near zero on FrontierMath, so its fall is likely the floor counterpart of the first-stage problem of Section~\ref{sec:extrap} rather than a real decline, and without it the never-named comparison no longer favours an index effect (0.17, wild $p=0.53$). (The never-named comparison also uses early placebo events of benchmarks that developers named only later, which is why it counts 10 benchmarks.) Developers' attention is not randomly assigned, and the never-named placebos differ from AA's inclusions in their relevance to the main lines of post-training. The placebo comparison therefore cannot carry causal weight on its own.

\begin{table}[t]\centering\small
\caption{The young never-indexed placebo benchmarks, one by one}\label{tab:placebolist}
\begin{minipage}{\linewidth}
\resizebox{\linewidth}{!}{\begin{tabular}{lllcccc}
\toprule
Benchmark & Source & Domain & Launch & Months after launch & Placebo jump (SE) & Post models \\
\midrule
\multicolumn{7}{l}{\emph{A. Never named by developers before the placebo event}} \\
APEX-Agents & Epoch AI & coding/agentic & 2026-01-21 & 6 & $0.93$ $(0.29)$ & 15 \\
FrontierCode & Epoch AI & coding/agentic & 2026-06-08 & 2 & $0.18$ $(0.59)$ & 8 \\
Code Migration & Vals.ai & coding/agentic & 2026-06-09 & 1, 2 & $-0.02$ $(0.32)$ & 20 \\
WeirdML & Epoch AI & coding/agentic & 2025-01-16 & 12 & $-0.32$ $(0.75)$ & 34 \\
Harvey's Legal Agent Benchmark v1 & Vals.ai & professional & 2026-06-05 & 1, 2 & $0.66$ $(0.35)$ & 21 \\
MedScribe & Vals.ai & professional & 2025-11-15 & 6 & $0.43$ $(0.25)$ & 28 \\
CaseLaw v2 & Vals.ai & professional & 2026-02-24 & 1 & $0.33$ $(1.27)$ & 10 \\
CorpFin v2 & Vals.ai & professional & 2025-11-17 & 4, 6 & $0.08$ $(0.23)$ & 38 \\
Legal Research Bench & Vals.ai & professional & 2026-06-04 & 1, 2 & $0.00$ $(0.59)$ & 21 \\
TaxEval v2 & Vals.ai & professional & 2025-09-20 & 4, 6, 9 & $-0.33$ $(0.21)$ & 49 \\
MedCode & Vals.ai & professional & 2025-11-03 & 6, 9 & $-0.43$ $(0.17)$ & 28 \\
Chess Puzzles & Epoch AI & reasoning & 2025-12-10 & 6 & $-0.03$ $(0.28)$ & 25 \\
FrontierMath-Tiers-1-3-v2-Private & Epoch AI & reasoning & 2026-06-12 & 1, 2 & $-0.58$ $(0.23)$ & 17 \\
FrontierMath-Tier-4-v2-Private & Epoch AI & reasoning & 2026-06-12 & 1, 2 & $-0.93$ $(0.29)$ & 17 \\
\multicolumn{7}{l}{\emph{B. Named by at least one developer before the event}} \\
ProgramBench & Vals.ai & coding/agentic & 2026-05-14 & 1, 2 & $1.09$ $(0.55)$ & 22 \\
DeepSWE & Epoch AI & coding/agentic & 2026-05-26 & 2 & $0.55$ $(0.38)$ & 8 \\
SimpleQA Verified & Epoch AI & knowledge & 2025-09-09 & 9 & $-0.77$ $(0.24)$ & 24 \\
MMMU Pro & Vals.ai & knowledge & 2025-11-13 & 6 & $-0.80$ $(0.43)$ & 19 \\
Finance Agent (v2) & Vals.ai & professional & 2026-05-06 & 1, 2, 3 & $0.68$ $(0.31)$ & 24 \\
EMB & Vals.ai & professional & 2026-06-21 & 1 & $-0.01$ $(0.43)$ & 15 \\
ProofBench & Epoch AI & reasoning & 2026-01-30 & 3, 4, 6 & $0.69$ $(0.40)$ & 32 \\
\bottomrule
\end{tabular}}
\par\smallskip\footnotesize\emph{Notes:} Every placebo benchmark usable at some age (at least 15 pre-event and 8 post-event models). Placebo jump: treated $\times$ post for that benchmark pooled over the ages at which it is usable (months after launch), with AA controls indexed throughout the window; standard errors are clustered by developer. Panel A: no developer had named the benchmark in launch materials before any of its placebo events. APEX-Agents, run by Epoch AI and also displayed by AA, is counted once. Domain classes from benchmark names.
\end{minipage}
\end{table}

\paragraph{Like with like.} The same distinction can be drawn among AA's own benchmarks. Eight had been named by at most one developer before inclusion (IFBench, AA-LCR, Terminal-Bench Hard, AA-Omniscience, CritPt, GDPval-AA, HLE Diamond and Terminal-Bench Science); the others had been reported by two or more (among them AIME 2025, $\tau^2$-Bench, Terminal-Bench 2.1 and 4.0, $\tau^3$-Banking and CritPt v2). Against placebo benchmarks of the same naming status and age, the unnamed AA benchmarks rise by 0.37 more (SE 0.24; wild $p=0.15$) and the named ones by 0.06 more (wild $p=0.73$; Table~\ref{tab:learning}, Panel C). The contrast comes from the placebo side rather than from AA's benchmarks: named AA benchmarks respond strongly themselves with the linear first stage ($\tau^3$-Banking 1.02, Terminal-Bench 2.1 0.54, although the latter falls to 0.13 in the same-capability comparison; Table~\ref{tab:units}), as do two of the unnamed ones (IFBench 0.99, GDPval-AA 0.40), while the other unnamed ones respond little (0.02 to 0.26; Table~\ref{tab:bybench}). What differs is that named placebo benchmarks also rise and never-named ones do not. Both comparisons rest on seven or eight AA benchmarks, and they do not show that inclusion matters more where developers were not already attending.

\paragraph{Bounds.} Subtracting from the inclusion effect the novelty implied by the never-named learning curve, with the uncertainty of both, gives an index effect of 0.44 with a 95\% interval of $-0.06$ to $0.94$ (Panel D). The interval excludes neither zero nor the whole inclusion effect, but its centre has moved from about zero (Table~\ref{tab:indexplacebo}) to about the main estimate.

\begin{figure}[t]\centering
\includegraphics[width=\linewidth]{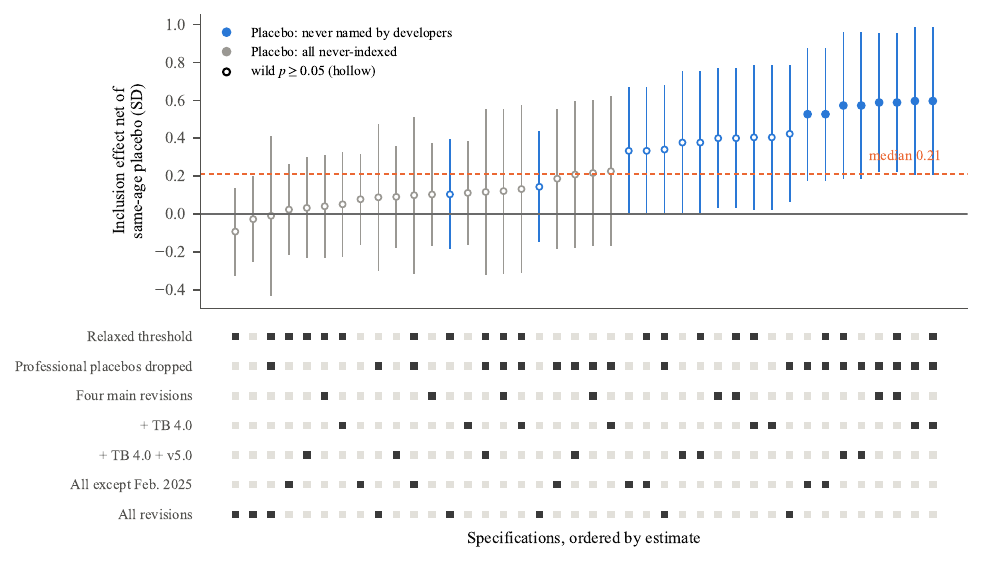}
\caption{Specification curve for the inclusion effect net of same-age placebo benchmarks. Each column is one combination of AA revisions, placebo sample (all young never-indexed benchmarks, grey, or those never named by developers, blue), professional-domain placebos (kept or dropped) and sample threshold (main: 15 pre-event and 8 post-event models per placebo benchmark; relaxed: 10 and 5). Points are estimates with 95\% intervals clustered by developer; filled points have wild-cluster-bootstrap $p<0.05$. The dashed line is the median.}\label{fig:speccurve}
\end{figure}

\paragraph{Specification curve.} The age-adjusted comparison involves choices: which AA revisions to include, which young benchmarks to use as placebo, whether to keep professional-domain placebos, and the minimum number of models. Figure~\ref{fig:speccurve} reports all 40 combinations as a specification curve \citep{simonsohn2020}. The median estimate is 0.21, and 92\% of estimates are positive. The decisive choice is the placebo. Net of all young never-indexed benchmarks, estimates range from $-0.09$ to 0.23 (median 0.09) and none is significant at 5\%. Net of those that no developer has named, they range from 0.10 to 0.60 (median 0.40); 90\% are significant at 10\% and 40\% at 5\%, the larger ones when professional-domain placebos are dropped. Including the February 2025 revision, whose controls are suspect, lowers the estimates in both groups. The two placebos answer different questions. If the early progress of young benchmarks that developers already report is itself a response to attention---the kind of response inclusion would also trigger---the never-named placebo is the right counterfactual, and the evidence favours an index effect. If it is maturation that would have happened anyway, all young benchmarks are the right counterfactual, and the data cannot distinguish an index effect from novelty. The retrospective data cannot tell which is right.

\begin{table}[t]\centering\small
\caption{Learning curves of young never-indexed benchmarks and the age-adjusted inclusion effect}\label{tab:learning}
\begin{minipage}{\linewidth}
\resizebox{\linewidth}{!}{\begin{tabular}{lccc}
\toprule
 & \multicolumn{2}{c}{Never-indexed benchmarks} & \\
Months after launch & All & Never named by developers & Benchmarks \\
\midrule
\multicolumn{4}{l}{\emph{A. Learning curve: rise after a placebo event at a given age}} \\
1 & $0.12$ $(0.20)$ & $-0.11$ $(0.25)$ & 9 / 6 \\
2 & $0.29$ $(0.19)$ & $-0.08$ $(0.29)$ & 9 / 6 \\
3 & $0.75^{***}$ $(0.27)$ & -- & 2 / 0 \\
4 & $0.13$ $(0.20)$ & $-0.27$ $(0.27)$ & 3 / 2 \\
6 & $0.02$ $(0.11)$ & $0.11$ $(0.13)$ & 8 / 6 \\
9 & $-0.54^{**}$ $(0.22)$ & $-0.40$ $(0.27)$ & 3 / 2 \\
\midrule
\multicolumn{4}{l}{\emph{B. Inclusion effect net of the same-age placebo (never-named placebo benchmarks)}} \\
AA revisions & Main sample & Relaxed sample & AA benchmarks \\
Four main revisions & $0.40$ $(0.19)$ [0.06] & $0.40$ $(0.19)$ [0.03] & 10 \\
+ Terminal-Bench 4.0 (Sept. 2026) & $0.40$ $(0.19)$ [0.06] & $0.40$ $(0.19)$ [0.06] & 11 \\
+ version 5.0 (Oct. 2026) & $0.38$ $(0.19)$ [0.06] & $0.38$ $(0.19)$ [0.08] & 14 \\
+ June 2024 (all except Feb. 2025) & $0.33$ $(0.17)$ [0.08] & $0.33$ $(0.17)$ [0.07] & 15 \\
All, including Feb. 2025 & $0.14$ $(0.15)$ [0.35] & $0.10$ $(0.15)$ [0.50] & 20 \\
\quad placebo: all never-indexed benchmarks & $0.11$ $(0.14)$ [0.44] & $0.05$ $(0.14)$ [0.69] & 11 \\
\quad professional-domain placebos excluded: Four main revisions & $0.59$ $(0.18)$ [0.02] & -- & 10 \\
\quad professional-domain placebos excluded: + held-out, June 2024 and version 5.0 & $0.53$ $(0.18)$ [0.05] & -- & 15 \\
\quad\quad and FrontierMath Tier 4: four main revisions & $0.40$ $(0.20)$ [0.07] & -- & 10 \\
\quad\quad and both FrontierMath tiers: four main revisions & $0.17$ $(0.25)$ [0.53] & -- & 10 \\
\midrule
\multicolumn{4}{l}{\emph{C. Like with like (main sample; Terminal-Bench 4.0, June 2024 and version 5.0 included)}} \\
AA benchmarks not named before inclusion vs. placebo never named & $0.37$ $(0.24)$ [0.15] & & 8 \\
AA benchmarks named before inclusion vs. placebo already named & $0.06$ $(0.18)$ [0.73] & & 7 \\
\midrule
\multicolumn{4}{l}{\emph{D. Inclusion effect minus the novelty implied by the never-named learning curve}} \\
Four main revisions and Terminal-Bench 4.0 & $0.44$ & $[-0.06, 0.94]$ & \\
\bottomrule
\end{tabular}}
\par\smallskip\footnotesize\emph{Notes:} Never-indexed benchmarks: Vals.ai benchmarks (launch = first Vals run), Epoch AI evaluations (launch = Epoch's benchmark release date) and evaluations AA displays but never indexed, launched 2025--26 and never in an AA index. ``Never named by developers'': no release in the launch-materials data (Appendix~\ref{app:launch}) reported the benchmark before the placebo event. Panel A: one stacked regression per age and sample; the last column gives the number of benchmarks (all / never named). Panel B: inclusion and placebo events estimated jointly at the base-model level, the placebo coefficient matched to each AA benchmark's age at inclusion; the coefficient is the inclusion effect net of the same-age placebo, wild-cluster-bootstrap $p$-value (1,999 replications) in brackets. Main sample: at least 15 pre-event and 8 post-event models per placebo benchmark; relaxed: 10 and 5. Panel C: AA benchmarks named before inclusion are those reported by at least two developers. Panel D: inclusion effect minus the never-named placebo at the matched age, 95\% interval from the joint covariance. Standard errors are clustered by developer. Significance stars in Panel A use clustered standard errors: \sym{*} $p<0.1$, \sym{**} $p<0.05$, \sym{***} $p<0.01$.
\end{minipage}
\end{table}

\begin{figure}[t]\centering
\includegraphics[width=\linewidth]{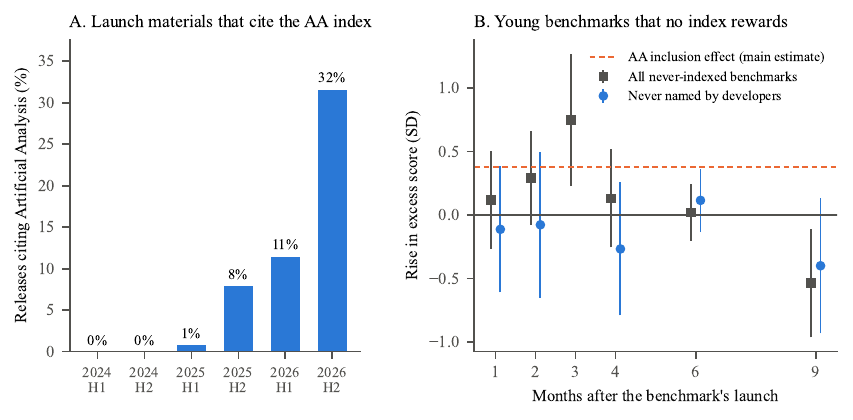}
\caption{Developer attention and the early progress of new benchmarks. Panel A: share of model releases whose launch material (Hugging Face model card at release or official announcement) cites Artificial Analysis, by half-year. Panel B: rise in excess score after a placebo event at the given number of months after launch, for young benchmarks that no index rewards, with 95\% intervals; grey: all such benchmarks; blue: those that no developer had named in its launch materials. The dashed line is the main inclusion effect.}\label{fig:launch}
\end{figure}

\section{Weight, visibility or time: what the evidence shows}\label{sec:mech}
The tests in this section ask which features of inclusion the rise follows. They should be read with the caveat of Section~\ref{sec:general}: none of them separates a response to the index from the early progress of new benchmarks. Further evidence on rank, public training data and developers' launch materials is in Appendix~\ref{app:launch}.

\paragraph{Publication versus inclusion.} For five treated benchmarks we can date publication separately from inclusion: IFBench (2025-07-03), $\tau^2$-Bench (2025-06-10), CritPt (2025-09-30), OpenAI's GDPval, on which GDPval-AA builds (2025-09-25), and AA-Omniscience (first archived 2025-11-19). Models released between publication and inclusion show no excess score (0.06, SE 0.10), while models released after inclusion do (0.46, SE 0.15). The difference is 0.39 (wild-bootstrap $p=0.008$; Appendix Table~\ref{tab:extra}; by benchmark, Appendix Table~\ref{tab:twoclock}). The data show no sign of an immediate response to publication. A gradual ramp from publication cannot be separated from a jump at inclusion in the AA data: with a linear trend in months since publication, the inclusion coefficient is $-0.04$ (SE 0.32). The Open LLM Leaderboard and the June 2024 AA revision, where publication and inclusion are far apart, are better tests of this alternative, and in both the effect appears at inclusion. The February 2025 revision points the other way (Appendix~\ref{app:early}).

\paragraph{Display without weight.} AA began displaying several evaluations that never entered the index. Two have enough pre-display models to estimate: MMMU-Pro (\citealp{yue2025mmmupro}; $-0.13$, SE 0.29) and ITBench (0.31, SE 0.30). Pooled, the display effect is 0.01 (SE 0.20), 0.37 SD smaller than the inclusion effect (SE 0.19, $p=0.048$; Table~\ref{tab:measure}, Panel C). Treated as if it entered the index at each AA event, MMMU-Pro rises relative to the controls over 2026 (0.32, SE 0.16), but it does not jump when AA starts displaying it, which points to a trend in visual reasoning rather than to a display effect.

\paragraph{Reweighting continuing benchmarks.} At the January 2026 revision, seven benchmarks stayed in the index while their weights changed by between $-0.04$ and $+0.06$; neither their novelty nor their visibility changed. Their excess scores tend to move with the weight change, though imprecisely: 3.1 SD per unit of weight (SE 2.2; wild-bootstrap $p=0.19$; permutation $p=0.45$).

\paragraph{Dose of index weight.} Inclusion and reweighting can be pooled. With the exact 2025 weights and the 2026 category weights (Section~\ref{sec:setting}), every benchmark in the four main stacks has a weight change at its event: newly indexed benchmarks gain between 1/16 and 1/6, and continuing benchmarks gain or lose up to 0.07 when the index is rebalanced. Regressing excess scores on the weight change interacted with post gives 2.9 standard deviations per unit of weight (SE 0.7) with the linear first stage and 2.8 (SE 0.5) in the same-capability comparison of Section~\ref{sec:extrap} (Table~\ref{tab:dose}, Panel A). Adding treated $\times$ post leaves the slope at 3.2 and 2.6 (wild $p=0.07$ and 0.001) and the inclusion term near zero ($-0.05$ and 0.03): the rise after inclusion is accounted for by the weight gained. Dropping MMLU-Pro, which lost weight while close to its ceiling, gives 2.5 and 2.3 (wild $p=0.14$ and 0.005). Among newly indexed benchmarks alone, whose weights range from 1/16 to 1/6, the slope is similar, 1.9 and 2.1, but not significant (wild $p\approx0.13$). A dose relation is what a response to the index predicts and what a response to novelty does not. Its weakness is that much of the variation in weight comes from continuing benchmarks and from two stacks.

\begin{table}[t]\centering\small
\caption{Dose of index weight and entry into sub-indices}\label{tab:dose}
\begin{minipage}{\linewidth}
\resizebox{\linewidth}{!}{\begin{tabular}{lcc}
\toprule
 & Linear first stage & Same-capability comparison \\
\midrule
\multicolumn{3}{l}{\emph{A. Index weight gained at the event (all benchmarks in the four main stacks)}} \\
Weight change $\times$ post & $2.92$ $(0.67)$ [$<$0.001] & $2.79$ $(0.48)$ [$<$0.001] \\
Weight change $\times$ post, with treated $\times$ post & $3.21$ $(1.52)$ [0.074] & $2.61$ $(0.74)$ [0.001] \\
\quad treated $\times$ post in that regression & $-0.05$ $(0.17)$ [0.803] & $0.03$ $(0.11)$ [0.801] \\
Weight change $\times$ post, with treated $\times$ post, excl.\ MMLU-Pro & $2.47$ $(1.51)$ [0.137] & $2.34$ $(0.73)$ [0.005] \\
Dose among newly indexed benchmarks only & $1.92$ $(1.23)$ [0.135] & $2.08$ $(1.31)$ [0.123] \\
\midrule
\multicolumn{3}{l}{\emph{B. Entry into an AA sub-index weeks after the main inclusion}} \\
Additional shift after entry (AIME 2025, $\tau^2$-Bench, Terminal-Bench Hard) & $-0.16$ $(0.19)$ [0.467] & \\
\bottomrule
\end{tabular}}
\par\smallskip\footnotesize\emph{Notes:} Panel A: coefficient on the index weight gained at the event $\times$ post, in pre-event residual SD per unit of weight; all newly indexed and control benchmarks of the four main stacks. Weights: exact for 2025; for 2026, the four-category structure of version 4 (Section~\ref{sec:setting}). Same-capability comparison: ten pre-event capability bins and a quadratic first stage fitted on the strongest half of pre-event models (Table~\ref{tab:extrap}, Panel C). Panel B: AIME 2025 entered the Math Index on 2025-09-15; $\tau^2$-Bench and Terminal-Bench Hard entered the Agentic Index (and Terminal-Bench Hard the Coding Index) on 2025-10-03. The coefficient is the additional shift for models released after that date, relative to IFBench and AA-LCR, with a separate term for models released one month or more after the main inclusion. Standard errors in parentheses, wild-cluster-bootstrap $p$-values in brackets; standard errors are clustered by developer.
\end{minipage}
\end{table}

\paragraph{Decomposition in the model.} The reweighting estimate is $A$ in equation~\eqref{eq:AB}, and the display estimate is $B$. Given the average weight gained by treated benchmarks ($\bar w=0.085$), the inclusion estimate implies $A=(0.378-B)/\bar w=4.4$, consistent with the reweighting estimate and with the pooled dose slope of 2.6 to 3.2 (Table~\ref{tab:structure}, Panel B; Table~\ref{tab:dose}). At face value almost all of the inclusion effect is a response to weight, but both components are imprecise.

\begin{table}[t]\centering\small
\caption{Model-based quantities}\label{tab:structure}
\begin{threeparttable}
\begin{tabular}{lcc}
\toprule
Quantity & Estimate & SE / 90\% interval \\
\midrule
\multicolumn{3}{l}{\emph{A. Adjustment dynamics, $\beta(t)=\beta_\infty(1-e^{-\rho t})$ fitted to the event studies}} \\
AA: long-run effect $\beta_\infty$ & $0.62$ & [0.33, 10.00] \\
AA: adjustment half-life (months) & $1.4$ & [0.1, 58.0] \\
Open LLM Leaderboard: $\beta_\infty$ & $0.38$ & [0.27, 0.83] \\
Open LLM Leaderboard: half-life (months) & $0.6$ & [0.1, 4.8] \\
\midrule
\multicolumn{3}{l}{\emph{B. Weight and visibility responses (SD of excess score)}} \\
$A=\mu\gamma^2/(\kappa\delta)$, per unit of index weight (intensive margin) & $3.09$ & $(2.21)$ \\
$B=\nu\gamma^2/(\kappa\delta)$, display without weight & $0.01$ & $(0.20)$ \\
$A$ implied by the inclusion estimate, $(\hat\beta-B)/\bar w$ & $4.38$ & \\
\midrule
\multicolumn{3}{l}{\emph{C. Rank at release (index rank among listed models)}} \\
Excess score, ranks 21+ & $0.268^{***}$ & $(0.094)$ \\
Additional, ranks 4--20 & $0.300^{***}$ & $(0.066)$ \\
Additional, ranks 1--3 & $0.755^{***}$ & $(0.156)$ \\
\bottomrule
\end{tabular}
\begin{tablenotes}\footnotesize
\item \emph{Notes:} Panel A: weighted non-linear least squares on the post-event event-study coefficients; intervals from 2,000 draws. Panel B: $A$ from reweighting, $B$ from display events, $\bar w$ the mean weight gained by treated benchmarks with exact weights. Panel C: treated $\times$ post interacted with rank groups at first appearance. \sym{*} $p<0.1$, \sym{**} $p<0.05$, \sym{***} $p<0.01$.
\end{tablenotes}
\end{threeparttable}
\end{table}

\section{What the design can and cannot identify}\label{sec:limits}

Several limits of the design deserve emphasis. The central one is that inclusion is neither random nor separated from benchmark age. AA tends to adopt recently published evaluations, so any analysis of inclusion must take a stand on how young benchmarks would have evolved without it. The placebo panel of Vals, Epoch AI and AA-displayed evaluations addresses this question but rests on 21 benchmarks, and on one to nine at any one age; some are rewarded by composites of their own, many are professional tests of law, finance and medicine, and the never-named subset owes its flatness largely to FrontierMath, on which most models score near zero. The separation of weight from visibility relies on two display-only events and one reweighting, so it serves as a consistency check rather than as an estimate of the two components.

A second set of limits concerns how capability and effort are measured. The controls are themselves indexed benchmarks, so continued optimisation of them pushes the counterfactual upward and biases the estimate toward zero; the February 2025 revision, whose only controls had entered the index eight months earlier, shows how large such drift can be, and how long the adjustment to inclusion lasts, and therefore which controls are clean, is not pinned down. Capability measured on never-indexed Epoch AI evaluations gives a similar estimate for the 2026 events, but Epoch's coverage is too thin for earlier ones. The opposite curvature of hard new benchmarks and saturating controls makes the estimate sensitive to how capability is controlled, between 0.24 and 0.38, and the January 2026 revision is not robust to that choice. Model fixed effects absorb shifts that raise all of a model's scores but not a larger reasoning budget that helps newly indexed benchmarks more, and the archive records evaluation cost only from October 2026. Nor can the design separate deliberate targeting from contamination that inclusion itself induces.

Finally, the response is confined to reasoning models. Targeted post-training of reasoning models, for which reinforcement learning on verifiable tasks is cheap, fits this pattern, but so does an advance in reasoning unrelated to the index that happens to favour the tests AA chose; a response of equal size on non-agentic benchmarks and none on displayed-only evaluations favour the first reading without excluding the second. The demand evidence is an association between usage and scores and does not identify what users would pay for the average targeted gain.

\section{Conclusion}

The descriptive finding is that when a benchmark enters the Artificial Analysis Intelligence Index, models released afterwards outperform their general capability on it by 0.24 to 0.38 standard deviations, depending on how capability is controlled, within models and within model families, worth about one index point. The rise builds over months, is measured at the same size by an independent evaluator, survives measuring capability on benchmarks that no index rewards, and is confined to reasoning models. Evaluations that are displayed but not weighted show no rise.

Whether this is a response to the index is not identified. Net of young benchmarks that no developer reports, the inclusion effect remains; net of all young benchmarks, it does not, and the retrospective data cannot say which comparison is right. A larger rise among models released longer after inclusion and a relation with the index weight gained point towards a response to the index but are weak. A single further revision has limited power, so a test on AA's next revisions would need to pool several. Whether users value the gains, and whether scores fall back after removal, cannot be answered with these data.

For leaderboard operators and other certifiers, three design lessons follow. Publishing exact component weights makes composite indices auditable; continuing to evaluate new models on retired benchmarks preserves the symmetric test of whether targeting reverses; and announcing revisions on a predictable schedule allows their effects to be studied under designs fixed in advance.

\clearpage
\bibliographystyle{plainnat}
\bibliography{refs_verified}

\clearpage
\appendix
\section{Targeted gains and demand}\label{sec:value}
\paragraph{Information in the gains.} If inclusion induced gains specific to a benchmark, a model's excess score on it would say less about its general capability afterwards. For models scored by Epoch AI, we residualise a composite of never-indexed evaluations on the stack's AA capability index and regress it on the model's excess score and its interaction with post. Before inclusion, the excess score on a newly indexed benchmark predicts capability that the AA controls miss (0.17, SE 0.05; control benchmarks: 0.00). After inclusion the slope changes by 0.02 (SE 0.10; Table~\ref{tab:treatinf}, Panel C). The gains do not become less informative about capability measured elsewhere, although a complete loss of information lies at the edge of the 95\% interval and the sample has only 12 developer clusters.

\begin{figure}[!htbp]\centering
\includegraphics[width=.6\linewidth]{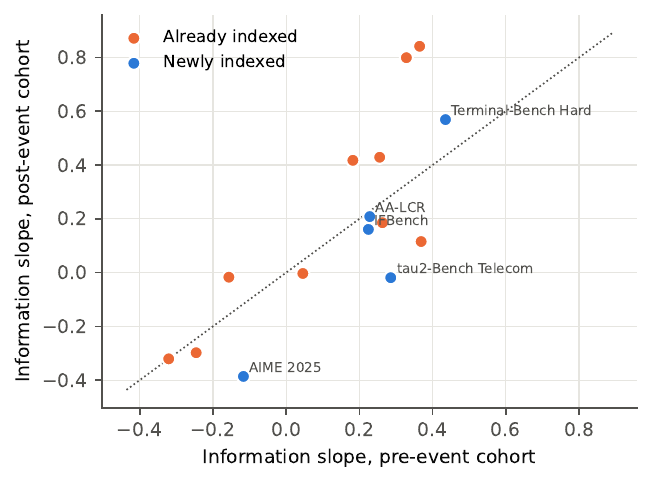}
\caption{Information slopes on later benchmarks before and after inclusion, 2025 events.}\label{fig:hl}
\end{figure}

\paragraph{Do newly indexed scores lose information?} If targeted gains were uninformative, the benchmark-specific component of a newly indexed score would predict untargeted outcomes less well after inclusion. We residualise both the outcome and the benchmark score on the stable benchmarks and compare slopes before and after inclusion, for newly and already indexed benchmarks. With launch-period OpenRouter usage as the outcome, the slope does not fall (difference $+0.04$, SE 0.06; $+0.11$ with log price partialled out; Table~\ref{tab:or}). With benchmarks introduced later as the outcome---for the 2025 events---it falls by 0.24 (SE 0.14; wild-bootstrap $p=0.11$), driven by $\tau^2$-Bench and AIME 2025, whose dispersion rose rather than fell (Appendix Table~\ref{tab:epoch} and Appendix Figure~\ref{fig:hl}). The loss of information, if any, is not saturation, and it does not show up in demand.

\paragraph{How is targeted gain related to demand?} In launch-period usage, one SD of general capability is associated with 1.91 more log points of usage (SE 0.27), and one SD of excess score on a newly indexed benchmark with 0.56 (SE 0.22). The ratio is $\varphi=0.29$ (90\% interval 0.09--0.53), against 0.27 for the same benchmarks before inclusion (Table~\ref{tab:phi}). Resampling developers jointly, the difference is 0.02 (90\% interval $-0.23$ to 0.29), or 0.03 ($-0.30$ to 0.39) with the conservative measurement-error correction.

Four concerns bear on this ratio. The first is measurement error, which attenuates both slopes. General capability is reliable: its split-half reliability is 0.93. For the excess score, the correlation between AA's and Vals' independent measurements on the same benchmark and models is 0.90 when both are residualised on the same controls. That figure overstates reliability, because control noise enters both residuals. Residualising the two measurements on disjoint halves of the controls gives a conservative 0.72. With the upper reliability, an errors-in-variables correction leaves $\varphi$ at 0.29. With the conservative reliability it is 0.38 (90\% interval 0.08--0.74), against 0.35 before inclusion. Even an implausibly low reliability of 0.5 gives 0.64 against 0.51. Instrumenting one half of the capability composite with the other gives 0.25. These reliabilities come from the Terminal-Bench family, the only benchmarks with two independent measurements, and applying them to other benchmarks is an assumption. The second is confounding by price and developer. Adding log price gives 0.34, and comparing models within developers gives 0.46, which shows that developer reputation does not drive the ratio downward. The third is interpretation. Usage is not willingness to pay, and the regression is not causal: buyers may respond to other attributes correlated with excess scores. A fourth concern is what the ratio can detect. It is identified by variation across models, so a targeted gain that every post-inclusion model shares is absorbed by the intercept and does not enter it. Targeting that differs across models does enter: the variance of the excess score net of general capability rises from 0.44 before inclusion to 0.78 after. If that additional variance were worthless and independent of the rest, the post-inclusion ratio would fall to about 0.15. That value lies inside the confidence interval of the estimate, so the data cannot rule it out. We therefore read $\varphi$ as a summary of how benchmark-specific variation relates to demand, about a third of the relation for general capability (0.25--0.46 across specifications), which is no weaker after inclusion than before. It is not a valuation of the average targeted gain.

One concern is that demand might respond to AA's published scores themselves. AA re-scorings, which change displayed ranks without changing models, provide a test. They do not move OpenRouter usage detectably within four weeks (Appendix~\ref{app:rescore}), which limits this concern.

\paragraph{Dynamics.} On the Open LLM Leaderboard, the fitted adjustment is fast: $\beta_\infty=0.38$, with a half-life of 0.6 months (90\% interval 0.1--4.8), consistent with community fine-tunes that can be retrained in days. For AA the point estimates are $\beta_\infty=0.62$ and a half-life of 1.4 months. The AA event study does not flatten within six months, however, so neither parameter is pinned down (Table~\ref{tab:structure}, Panel A). How much an evaluator gains by rotating benchmarks depends on how fast targeting builds up and on how little the targeted gains are worth; the first is imprecise and the second is not identified here.

\begin{table}[!htbp]\centering\small
\caption{Targeted gains and demand: the ratio $\varphi$ under alternative specifications}\label{tab:phi}
\begin{threeparttable}
\begin{tabular}{lcccc}
\toprule
 & \multicolumn{2}{c}{Post-inclusion} & \multicolumn{2}{c}{Pre-inclusion} \\
Specification & $\varphi$ & 90\% interval & $\varphi$ & 90\% interval \\
\midrule
OLS (baseline) & 0.29 & [0.09, 0.53] & 0.27 & [0.01, 0.52] \\
Errors-in-variables (reliabilities) & 0.29 & [0.07, 0.54] & 0.29 & [-0.00, 0.54] \\
Errors-in-variables, conservative reliability & 0.38 & [0.08, 0.74] & 0.35 & [0.01, 0.66] \\
Errors-in-variables, excess reliability 0.7 & 0.40 &  & 0.36 &  \\
Errors-in-variables, excess reliability 0.5 & 0.64 &  & 0.51 &  \\
IV for general capability (split controls) & 0.25 &  & 0.25 &  \\
OLS + log price & 0.34 &  & 0.27 &  \\
OLS + developer fixed effects & 0.46 &  & 0.43 &  \\
\midrule
Post minus pre, OLS (baseline) & \multicolumn{4}{l}{0.02 [-0.23, 0.29]} \\
Post minus pre, Errors-in-variables, conservative reliability & \multicolumn{4}{l}{0.03 [-0.30, 0.39]} \\
Net variance of excess score, pre / post inclusion & \multicolumn{4}{l}{0.44 / 0.78} \\
Post $\varphi$ if the targeted component were worthless & \multicolumn{4}{l}{0.15} \\
\midrule
Reliability of excess score (AA vs.\ Vals, same controls, $n=83$) & \multicolumn{4}{l}{0.90} \\
Reliability of excess score (disjoint controls, conservative, $n=83$) & \multicolumn{4}{l}{0.72} \\
Reliability of general capability (split-half, Spearman--Brown) & \multicolumn{4}{l}{0.93} \\
\bottomrule
\end{tabular}

\begin{tablenotes}\footnotesize
\item \emph{Notes:} $\varphi$ is the coefficient on the excess score divided by the coefficient on general capability in a regression of log OpenRouter tokens in a model's first eight weeks. One observation per model; 90\% intervals from 2,000 developer-cluster bootstrap draws. Errors-in-variables rows use the upper reliability (same controls), the conservative reliability (disjoint controls), or the stated value for the excess score, with the split-half reliability for general capability. ``Post minus pre'' resamples developers jointly for both samples. The net variance is the residual variance of the excess score after partialling out general capability; the last row of that panel is the pre-inclusion ratio scaled by the ratio of net variances, the post-inclusion value expected if the additional variance were worthless. The IV specification instruments the mean of half of the control benchmarks with the mean of the other half.
\end{tablenotes}
\end{threeparttable}
\end{table}

\begin{table}[!htbp]\centering\small
\caption{Information slopes with OpenRouter launch usage as the yardstick}\label{tab:or}
\begin{threeparttable}
\begin{tabular}{lcc}
\toprule
 & No price control & Log price partialled out \\
\midrule
Slope, already indexed, pre & $0.054^{***}$ $(0.017)$ & $0.056^{***}$ $(0.016)$ \\
$\Delta$ slope post, already indexed & $-0.025$ $(0.024)$ & $-0.042$ $(0.026)$ \\
Extra slope, newly indexed, pre & $0.126^{***}$ $(0.040)$ & $0.083^{*}$ $(0.045)$ \\
$\Delta$ slope post, newly $-$ already indexed & $0.038$ $(0.062)$ & $0.105$ $(0.080)$ \\
\midrule
Models (post-event) & 231 (159) & 175 (134) \\
\bottomrule
\end{tabular}
\begin{tablenotes}\footnotesize
\item \emph{Notes:} Yardstick and benchmark score residualised on the stable benchmarks (pre-event fit); slope of the yardstick residual on the benchmark residual, allowed to differ before/after and between newly and already indexed benchmarks. Standard errors are clustered by developer. \sym{*} $p<0.1$, \sym{**} $p<0.05$, \sym{***} $p<0.01$.
\end{tablenotes}
\end{threeparttable}
\end{table}

\FloatBarrier
\section{Additional tables}

\begin{table}[!htbp]\centering\small
\caption{Within-model and within-family estimates, index points, and the Holm adjustment}\label{tab:inference}
\begin{threeparttable}
\begin{tabular}{lcc}
\toprule
 & Estimate & SE / interval \\
\midrule
\multicolumn{3}{l}{\emph{A. Within models and model families}} \\
Model $\times$ stack fixed effects & $0.380^{***}$ & $(0.081)$ \\
Adding family $\times$ stack $\times$ benchmark effects & $0.354^{***}$ & $(0.050)$ \\
\quad families with models on both sides only & $0.354^{***}$ & $(0.051)$ \\
\midrule
\multicolumn{3}{l}{\emph{B. Index points gained per post-event model (exact weights; places in the top 20)}} \\
2025-08-05 revision: index points & $1.26$ & [-0.06, 2.58] \\
\quad places in the top 20 & $3.6$ & [-0.2, 7.4] \\
2025-09-04 revision: index points & $1.00$ & [0.16, 1.85] \\
\quad places in the top 20 & $2.9$ & [0.4, 5.3] \\
\midrule
\multicolumn{3}{l}{\emph{C. Holm adjustment over the supporting estimates ($p$, adjusted $p$)}} \\
Main estimate (wild bootstrap) & 0.0000 & 0.0000 \\
Reasoning-specific first stage & 0.0010 & 0.0050 \\
Open LLM Leaderboard & 0.0012 & 0.0050 \\
Never-indexed capability, 2026 & 0.0020 & 0.0060 \\
Vals harness, Terminal-Bench 2.1 & 0.0192 & 0.0383 \\
Held-out Terminal-Bench 4.0 & 0.0294 & 0.0383 \\
\bottomrule
\end{tabular}
\begin{tablenotes}\footnotesize
\item \emph{Notes:} Panel A: the main specification with model $\times$ stack fixed effects, then with family $\times$ stack $\times$ benchmark effects (family: developer and first word of the model name); fixed effects absorbed by alternating projections; standard errors are clustered by developer. Panel B: one regression per 2025 revision with a treated $\times$ post term per benchmark in percentage points, weighted by the exact index weights; places use the median gap between adjacent ranks among the top 20 models (0.35 points). Panel C: $p$-values from the main tables (wild bootstrap where reported) and Holm-adjusted $p$-values over the six estimates.
\end{tablenotes}
\end{threeparttable}
\end{table}

\begin{table}[!htbp]\centering\small
\caption{Further tests: reweighting, publication versus inclusion, inference}\label{tab:extra}
\begin{threeparttable}
\begin{tabular}{lccccc}
\toprule
Test & Estimate & SE & Wild-bootstrap $p$ & Models & Clusters \\
\midrule
\multicolumn{6}{l}{\emph{A. Intensive margin: weight changes of continuing benchmarks (per unit of index weight)}} \\
v4.0, seven continuing benchmarks & $3.089$ & $(2.206)$ & 0.187; perm.\ 0.45 & 265 & 42 \\
\quad drop Terminal-Bench Hard & $3.787$ & $(6.335)$ & 0.581 & 265 & 42 \\
\quad drop HLE & $2.965^{*}$ & $(1.638)$ & 0.070 & 265 & 42 \\
v4.0 and v4.1 pooled & $1.089$ & $(2.089)$ & 0.639 & 362 & 49 \\
\midrule
\multicolumn{6}{l}{\emph{B. Two clocks: publication versus inclusion (IFBench, $\tau^2$-Bench, CritPt, GDPval-AA, AA-Omniscience)}} \\
Published, not yet indexed & $0.061$ & $(0.097)$ & 0.556 & 413 & 49 \\
Indexed & $0.456^{***}$ & $(0.151)$ & 0.004 & 413 & 49 \\
Indexed $-$ published, not yet indexed & $0.395^{***}$ & $(0.141)$ & 0.008 & 413 & 49 \\
Indexed, net of linear trend since publication & $-0.039$ & $(0.320)$ & 0.862 & 413 & 49 \\
\quad trend per month since publication & $0.108^{**}$ & $(0.055)$ & 0.138 & 413 & 49 \\
\midrule
\multicolumn{6}{l}{\emph{C. Inference and functional form}} \\
Main estimate & $0.378^{***}$ & $(0.079)$ & $<0.001$ & 506 & 54 \\
Rank-based inverse-normal scores & $0.436^{***}$ & $(0.091)$ & $<0.001$ & 506 & 54 \\
Base-model level (best tier) & $0.326^{***}$ & $(0.073)$ & $<0.001$ & 324 & 54 \\
Ten largest labs & $0.305^{***}$ & $(0.073)$ & 0.002 & 321 & 10 \\
MMMU-Pro (shown, never indexed) & $0.315^{*}$ & $(0.164)$ & 0.112 & 506 & 54 \\
Information slope, newly $-$ already indexed & $-0.238^{*}$ & $(0.138)$ & 0.108 & 226 & 36 \\
\bottomrule
\end{tabular}
\begin{tablenotes}\footnotesize
\item \emph{Notes:} Wild-cluster-bootstrap $p$-values (Rademacher, 4,999 replications). Panel A: excess score of continuing benchmarks on the change in their index weight $\times$ post; ``perm.'' permutes weight changes across the seven benchmarks. Panel B: one stack per treated benchmark; ``published, not yet indexed'' are models released between publication and inclusion. \sym{*} $p<0.1$, \sym{**} $p<0.05$, \sym{***} $p<0.01$.
\end{tablenotes}
\end{threeparttable}
\end{table}

\begin{table}[!htbp]\centering\small
\caption{Publication versus inclusion by benchmark}\label{tab:twoclock}
\begin{threeparttable}
\begin{tabular}{lccrrr}
\toprule
Benchmark & Published, not indexed & Indexed & $N$ before & $N$ between & $N$ after \\
\midrule
IFBench & $-0.24$ $(0.27)$ & $0.93$ $(0.28)$ & 65 & 23 & 149 \\
$\tau^2$-Bench Telecom & $-0.02$ $(0.24)$ & $0.27$ $(0.27)$ & 46 & 65 & 116 \\
CritPt & $0.10$ $(0.18)$ & $0.23$ $(0.32)$ & 59 & 89 & 150 \\
GDPval-AA & $0.38$ $(0.21)$ & $0.94$ $(0.20)$ & 43 & 81 & 135 \\
AA-Omniscience & $-0.15$ $(0.16)$ & $0.07$ $(0.16)$ & 93 & 54 & 150 \\
\bottomrule
\end{tabular}
\begin{tablenotes}\footnotesize
\item \emph{Notes:} Coefficients (SE) relative to models released before publication.
\end{tablenotes}
\end{threeparttable}
\end{table}

\begin{table}[!htbp]\centering\small
\caption{Never-indexed benchmarks, AIME removal (Epoch) and information slopes on later benchmarks}\label{tab:epoch}
\begin{threeparttable}
\begin{tabular}{lccrr}
\toprule
Comparison & $\hat\beta$ & SE & Obs. & Treated models post \\
\midrule
\multicolumn{5}{l}{\emph{A. Never-indexed benchmarks (matched AA--Epoch base models)}} \\
Newly indexed vs.\ already indexed & $0.326^{***}$ & $(0.073)$ & 5118 & 243 \\
Never indexed vs.\ already indexed & $-0.214$ & $(0.346)$ & 3778 & 36 \\
Newly indexed vs.\ never indexed & $0.925^{**}$ & $(0.414)$ & 1666 & 243 \\
\emph{B. Removal:} OTIS Mock AIME after AIME left (2026-01-07) & $-0.196$ & $(0.247)$ & 887 & 30 \\
\midrule
\multicolumn{5}{l}{\emph{C. Information slope on future AA benchmarks (2025 events)}} \\
Slope, already indexed, pre & $0.117^{***}$ & $(0.031)$ & 3335 & 146 \\
$\Delta$ slope post, already indexed & $0.112^{**}$ & $(0.057)$ & 3335 & 146 \\
Extra slope, newly indexed, pre & $0.117$ & $(0.081)$ & 3335 & 146 \\
$\Delta$ slope post, newly indexed $-$ already indexed & $-0.238^{*}$ & $(0.138)$ & 3335 & 146 \\
\bottomrule
\end{tabular}
\begin{tablenotes}\footnotesize
\item \emph{Notes:} Panel A: AA models matched to Epoch AI; never-indexed benchmarks are FrontierMath, Chess Puzzles, SimpleQA Verified, Mystery Game Puzzles, ARC-AGI-2 and WeirdML. Panel B: Epoch's OTIS Mock AIME after the 2026-01-07 removal. Panel C: 2025 events; yardstick is the mean of AA-Omniscience, CritPt and GDPval-AA, introduced after the window. \sym{*} $p<0.1$, \sym{**} $p<0.05$, \sym{***} $p<0.01$.
\end{tablenotes}
\end{threeparttable}
\end{table}

\begin{table}[!htbp]\centering\small
\caption{New Hugging Face datasets referencing a benchmark after inclusion (Poisson)}\label{tab:hf}
\begin{threeparttable}
\begin{tabular}{llccc}
\toprule
Datasets & Controls & No age ramp & With age ramp & $N$ \\
\midrule
All referencing & Already indexed & $4.17^{***}$ $(1.60)$ & $1.66$ $(1.67)$ & 231 \\
All referencing & Never indexed & $1.54$ $(1.29)$ & $0.42$ $(0.92)$ & 287 \\
Training-oriented & Already indexed & $3.57^{**}$ $(1.51)$ & $-0.14$ $(1.47)$ & 231 \\
Training-oriented & Never indexed & $3.32^{**}$ $(1.47)$ & $1.02$ $(1.25)$ & 287 \\
\bottomrule
\end{tabular}
\begin{tablenotes}\footnotesize
\item \emph{Notes:} Monthly counts, 2024-07 to 2026-10, benchmark and month effects; treated benchmarks enter from publication. ``Age ramp'' adds log(1 + months since publication). Clusters are benchmarks. \sym{*} $p<0.1$, \sym{**} $p<0.05$, \sym{***} $p<0.01$.
\end{tablenotes}
\end{threeparttable}
\end{table}

\begin{table}[!htbp]\centering\small
\caption{Recovered index weights of proportion-scored benchmarks by version}\label{tab:weights}
\begin{threeparttable}
\begin{tabular}{lccccc}
\toprule
Benchmark & v3 & v4.0 & v4.1 & $\Delta$ v4.0 & IQR v4.0 \\
\midrule
GPQA Diamond & $0.100$ & $0.076$ & $0.059$ & $-0.024$ & $0.009$ \\
HLE & $0.100$ & $0.122$ & $0.147$ & $+0.022$ & $0.018$ \\
SciCode & $0.100$ & $0.090$ & $0.079$ & $-0.010$ & $0.011$ \\
IFBench & $0.100$ & $0.060$ & $-0.011$ & $-0.040$ & $0.002$ \\
AA-LCR & $0.100$ & $0.061$ & $0.055$ & $-0.039$ & $0.002$ \\
$\tau^2$-Bench Telecom & $0.100$ & $0.084$ & $0.004$ & $-0.016$ & $0.001$ \\
Terminal-Bench Hard & $0.100$ & $0.163$ & $-0.004$ & $+0.062$ & $0.012$ \\
CritPt & $-0.002$ & $0.059$ & $0.042$ & $+0.061$ & $0.044$ \\
\bottomrule
\end{tabular}
\begin{tablenotes}\footnotesize
\item \emph{Notes:} Median regression coefficient across each version's snapshots; v3 weights are exactly 0.10. Near-zero v4.1 weights for IFBench, $\tau^2$-Bench and Terminal-Bench Hard confirm their removal. GDPval-AA (an Elo rating) enters through AA's normalised score and AA-Omniscience (an index from $-100$ to $+100$) through its index score together with its accuracy component, which is nearly collinear with it; their weights in version 4 are therefore read from the category structure (Section~\ref{sec:setting}) rather than from the regression.
\end{tablenotes}
\end{threeparttable}
\end{table}

\begin{table}[!htbp]\centering\small
\caption{Excess score after inclusion by benchmark, all six revisions, with months public at inclusion}\label{tab:bybenchage}
\begin{threeparttable}
\begin{tabular}{llcccr}
\toprule
Event & Benchmark & Months public & $\hat\beta$ & SE & Pre / post \\
\midrule
2024-06-24 & GPQA & 7.1 & $0.468$ & $(0.369)$ & 33 / 59 \\
2024-06-24 & MATH & 39.7 & $1.122^{***}$ & $(0.248)$ & 31 / 39 \\
2025-02-16 & AIME 2024 & 12.5 & $-0.198$ & $(0.281)$ & 61 / 97 \\
2025-02-16 & HLE & 0.8 & $0.608^{**}$ & $(0.237)$ & 59 / 97 \\
2025-02-16 & LiveCodeBench & 11.2 & $-0.092$ & $(0.181)$ & 59 / 96 \\
2025-02-16 & MMLU-Pro & 8.5 & $-1.018^{***}$ & $(0.165)$ & 58 / 97 \\
2025-02-16 & SciCode & 7.0 & $-0.924^{***}$ & $(0.158)$ & 60 / 97 \\
2025-08-05 & AIME 2025 & 5.9 & $0.279$ & $(0.175)$ & 87 / 149 \\
2025-08-05 & IFBench & 1.1 & $0.989^{***}$ & $(0.285)$ & 88 / 149 \\
2025-08-05 & AA-LCR & 0.0 & $0.256$ & $(0.229)$ & 79 / 140 \\
2025-09-04 & $\tau^2$-Bench Telecom & 2.8 & $0.281$ & $(0.208)$ & 111 / 116 \\
2025-09-04 & Terminal-Bench Hard & 3.5 & $0.175$ & $(0.171)$ & 110 / 117 \\
2026-01-07 & CritPt & 3.3 & $0.020$ & $(0.218)$ & 116 / 148 \\
2026-01-07 & GDPval-AA & 3.4 & $0.397^{**}$ & $(0.192)$ & 101 / 135 \\
2026-01-07 & AA-Omniscience & 1.6 & $0.146$ & $(0.185)$ & 116 / 148 \\
2026-06-16 & $\tau^3$-Banking & 3.4 & $1.021^{***}$ & $(0.375)$ & 62 / 92 \\
2026-06-16 & Terminal-Bench 2.1 & 1.3 & $0.540^{***}$ & $(0.133)$ & 81 / 94 \\
\bottomrule
\end{tabular}
\begin{tablenotes}\footnotesize
\item \emph{Notes:} One treated benchmark per regression with that stack's controls; clustered by developer. GPQA and MATH in 2024 are the Quality Index versions. \sym{*} $p<0.1$, \sym{**} $p<0.05$, \sym{***} $p<0.01$.
\end{tablenotes}
\end{threeparttable}
\end{table}

\clearpage
\section{Additional figures}

\begin{figure}[!htbp]\centering
\includegraphics[width=\linewidth]{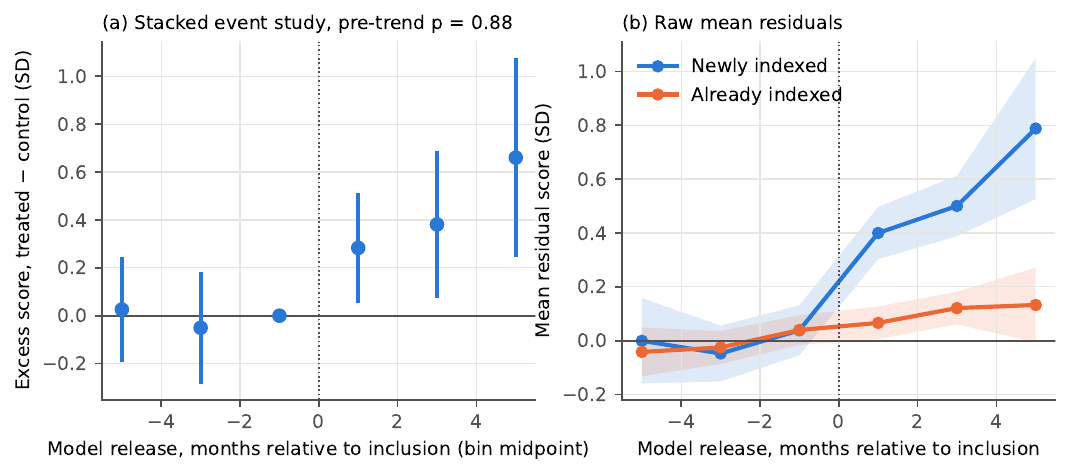}
\caption{AA event study (a) and raw mean excess scores for newly and already indexed benchmarks (b).}\label{fig:es}
\end{figure}

\begin{figure}[!htbp]\centering
\includegraphics[width=.7\linewidth]{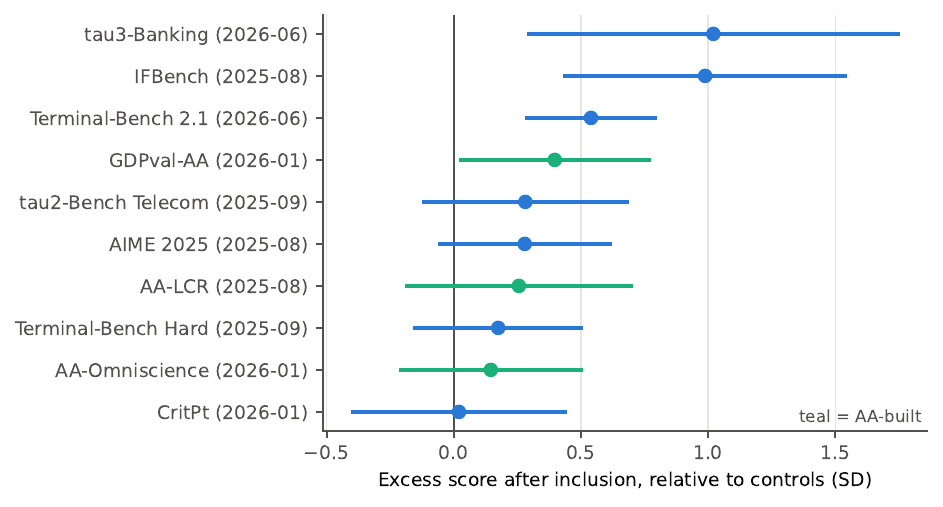}
\caption{Excess score after inclusion by benchmark, 95\% intervals; teal markers are AA-built benchmarks.}\label{fig:bybench}
\end{figure}

\begin{figure}[!htbp]\centering
\includegraphics[width=.6\linewidth]{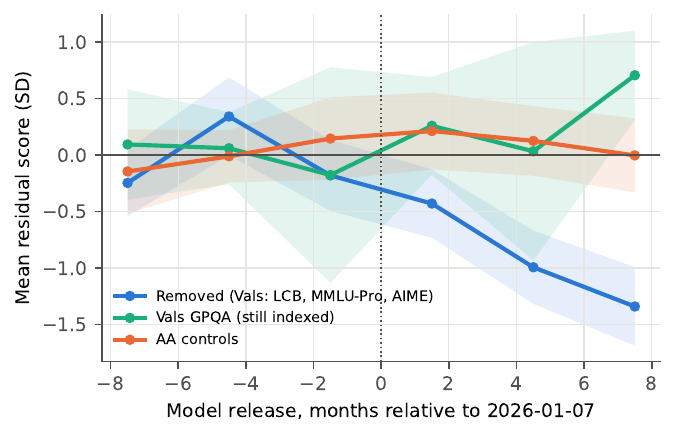}
\caption{Mean excess scores around the 2026-01-07 removal, logit-linear first stage: Vals' LiveCodeBench, MMLU-Pro and AIME (removed), Vals' GPQA (still indexed) and AA controls.}\label{fig:valsremoval}
\end{figure}

\begin{figure}[!htbp]\centering
\includegraphics[width=.8\linewidth]{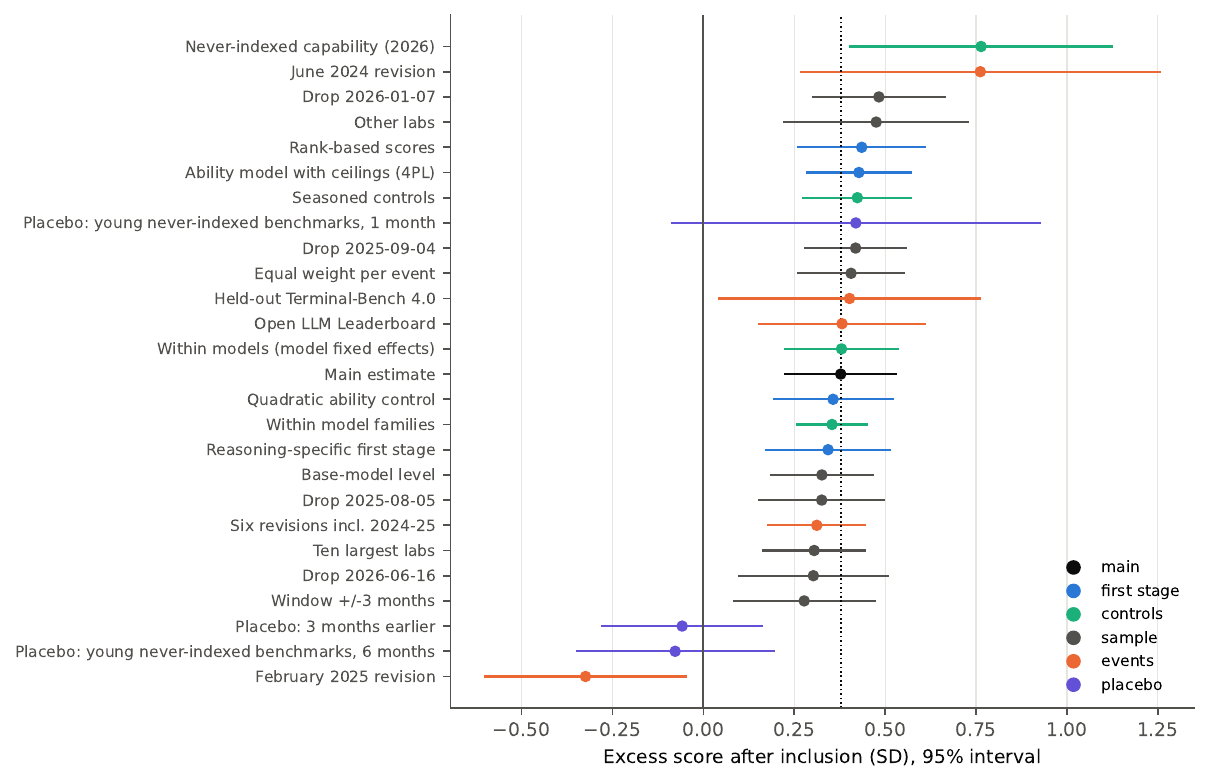}
\caption{All estimates of the inclusion effect reported in the paper and the three placebos, sorted, with 95\% intervals. Black: main estimate (dotted line); blue: first-stage variants; green: alternative controls; grey: samples; orange: other events and leaderboards; violet: placebo.}\label{fig:spec}
\end{figure}

\clearpage
\section{Removal: an open test}\label{sec:removal}

The symmetric test asks whether a benchmark falls behind once it leaves the index. AA stopped scoring new models on removed benchmarks, so the test needs another evaluator. Vals.ai kept running LiveCodeBench, MMLU-Pro and AIME after AA removed them on 2026-01-07, and kept running GPQA, which stayed in the index until September 2026. Under the baseline first stage, Vals' scores on the removed benchmarks fall by 0.96 SD relative to AA's controls (wild $p=0.02$) and by 1.21 SD relative to Vals' own GPQA (wild $p=0.01$; Table~\ref{tab:vals}, Panel A). The decline grows over the following months (Appendix Figure~\ref{fig:valsremoval}).

The result does not survive the ceiling-aware first stage. With estimated ceilings, the decline halves against AA's controls ($-0.50$, SE 0.17) and disappears against Vals' GPQA ($-0.00$, SE 0.30; Table~\ref{tab:measure}, Panel B). MMLU-Pro and AIME are close to their ceilings for frontier models, and saturation explains most of the baseline decline. Smaller independent tests are inconclusive:
\begin{itemize}
\item Epoch AI's OTIS Mock AIME gives $-0.20$ (SE 0.25, 30 post-removal models).
\item MathArena's February 2026 AIME and HMMT give $+0.21$ (SE 0.40, only 5 pre-removal models).
\item LiveCodeBench's own leaderboard stopped updating in August 2025.
\end{itemize}
AA's own archive contains one removal with continued scoring. HumanEval left the index in February 2025 and was scored for 73 models released in the following six months. Relative to GPQA and MATH-500 it falls by 0.61 SD (wild $p=0.04$), but by only 0.07 with the ceiling-aware first stage: 38\% of post-removal models score within five points of its ceiling (Table~\ref{tab:early}, Panel C). The pattern is the same as for Vals: a decline that saturation explains.
Version 5.0 (2026-10-29) removed HLE, SciCode, AA-LCR and GDPval-AA. AA scores few new models on them: on its leaderboard as of 2026-11-18, SciCode and GDPval-AA carry scores for 7--8 of 30 post-removal models, and HLE and AA-LCR are no longer displayed. We will re-estimate the removal effect if enough post-removal scores accumulate, but the removal test is unlikely to become feasible from AA's pages alone.

\begin{table}[t]\centering\small
\caption{An independent evaluator (Vals.ai): removal and harness}\label{tab:vals}
\begin{threeparttable}
\begin{tabular}{lccrrr}
\toprule
Comparison & $\hat\beta$ (SD) & SE & Pre & Post & Wild $p$ \\
\midrule
\multicolumn{6}{l}{\emph{A. Removal of AIME 2025, LiveCodeBench and MMLU-Pro from the AA index (2026-01-07), scored by Vals}} \\
Removed (LCB, MMLU-Pro, AIME) vs.\ AA controls & $-0.956^{***}$ & $(0.254)$ & 37 & 51 & 0.020 \\
Removed vs.\ Vals GPQA (same evaluator, still indexed) & $-1.213^{***}$ & $(0.269)$ & 37 & 51 & 0.010 \\
\quad LiveCodeBench & $-0.975^{**}$ & $(0.386)$ & 37 & 48 &  \\
\quad MMLU-Pro & $-1.167^{***}$ & $(0.233)$ & 32 & 49 &  \\
\quad AIME & $-0.516^{*}$ & $(0.298)$ & 32 & 15 &  \\
Placebo: Vals GPQA vs.\ AA controls & $0.257$ & $(0.259)$ & 33 & 49 &  \\
Rank-based scores & $-1.195^{***}$ & $(0.322)$ & 37 & 51 &  \\
Below-median-ability models only & $-0.263$ & $(0.396)$ & 32 & 12 &  \\
\midrule
\multicolumn{6}{l}{\emph{B. Inclusion effect on the same models, measured by Vals and by AA}} \\
Terminal-Bench 2.1, Vals harness & $0.880^{**}$ & $(0.376)$ & 24 & 23 & \\
Terminal-Bench 2.1, AA harness & $0.906^{***}$ & $(0.296)$ & 24 & 23 & \\
Terminal-Bench 4.0, Vals harness & $1.154^{*}$ & $(0.684)$ & 19 & 17 & \\
Terminal-Bench 4.0, AA harness & $1.294^{*}$ & $(0.739)$ & 19 & 17 & \\
\bottomrule
\end{tabular}
\begin{tablenotes}\footnotesize
\item \emph{Notes:} Vals models matched to AA base models by name; release dates and control scores from AA; best reasoning-effort setting. Panel A: window 2025-02-16 to 2026-09-05; logit-linear first stage (see Table~\ref{tab:measure}, Panel B, for the ceiling-aware version). Panel B: models scored by both evaluators. \sym{*} $p<0.1$, \sym{**} $p<0.05$, \sym{***} $p<0.01$.
\end{tablenotes}
\end{threeparttable}
\end{table}

\clearpage
\section{Earlier revisions of the index}\label{app:early}
The 2024--25 archive adds two events (Table~\ref{tab:early}). They differ from the main events in one useful way: most of the benchmarks that entered had been public for a long time.

\paragraph{GPQA and MATH enter the Quality Index (June 2024).} With MMLU and HumanEval as controls, excess scores on GPQA and MATH rise by 0.76 SD after inclusion (SE 0.25; wild $p=0.003$; 33 pre-event and 59 post-event models). Treated-minus-control means are flat in the year before ($-0.15$ and $-0.09$ in the two preceding quarters) and jump to 0.56 and 0.87 afterwards. The estimate is 0.69 with the ability model, 0.76 among non-reasoning models and 0.56 (SE 0.28) with the Arena rating as a third control. GPQA had been public for seven months and MATH for more than three years.

\paragraph{The switch to Intelligence Index v1 (February 2025).} MMLU-Pro, HLE, LiveCodeBench, SciCode and AIME 2024 entered; GPQA and MATH-500 stayed and are the only possible controls. The estimate is $-0.32$ (SE 0.14), driven by MMLU-Pro ($-1.02$) and SciCode ($-0.92$); HLE, published three weeks earlier, rises (0.61); without it the estimate is $-0.56$. The decline is not about reasoning models: among non-reasoning models it is $-0.42$. Two facts point to the controls. GPQA and MATH had entered the index eight months earlier, and the June 2024 event study was still rising at the end of its window. And HumanEval, which left the index at this revision but continued to be scored, falls even further relative to them ($-0.61$). Benchmarks entering and leaving the index thus both fell behind GPQA and MATH-500. The comparison between them, which does not depend on the controls, is $+0.29$ (SE 0.21), and close to zero with the ability model, because HumanEval is near its ceiling. With two controls drawn from the domain where reasoning-oriented training advanced fastest, this event cannot separate a response to the index from a trend in the controls, and we report it rather than drop it.

\begin{figure}[tbp]\centering
\includegraphics[width=.66\linewidth]{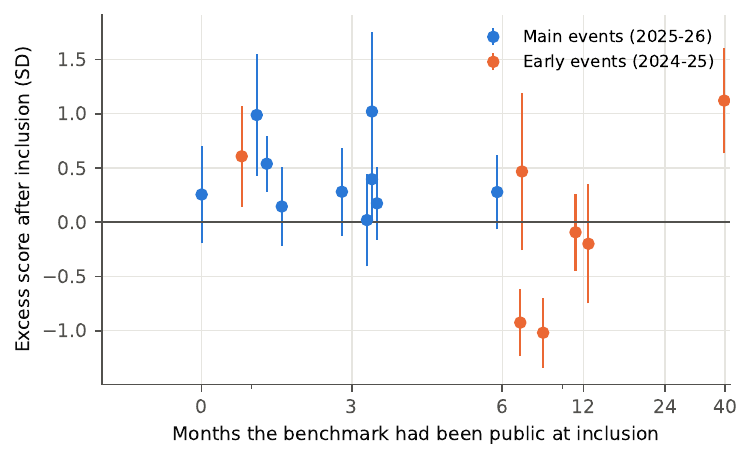}
\caption{Excess score after inclusion by benchmark and the number of months the benchmark had been public at inclusion, with 95\% intervals. Blue: the four main AA revisions; orange: the 2024 Quality Index revision (GPQA, MATH) and the February 2025 switch to Intelligence Index v1. The five February 2025 benchmarks, four of them below zero, share two controls that had themselves entered the index eight months earlier.}\label{fig:age}
\end{figure}

\paragraph{Pooled, and the age of benchmarks.} Over all six revisions the estimate is 0.31 (SE 0.07). The early events also bear on a threat raised by the main sample: the benchmarks with the largest responses in 2025--26 (IFBench, $\tau^3$-Banking, Terminal-Bench 2.1) had been public for one to four months when they entered, and new benchmarks may improve quickly for reasons unrelated to the index. Figure~\ref{fig:age} and Table~\ref{tab:age}, Panel A, relate the response to the time a benchmark had been public; Table~\ref{tab:bybenchage} reports each benchmark separately. Over six events, benchmarks public for less than six months respond by 0.41 and older ones by 0.70 less, $-0.29$ in total, which would suggest a novelty effect. But every older benchmark comes from the two early revisions. Without the February 2025 revision, older benchmarks respond more, not less (additional effect 0.38, SE 0.28). The age question therefore turns on one event whose controls are suspect.

\begin{table}[tbp]\centering\small
\caption{Earlier index revisions recovered from the 2024--25 archive}\label{tab:early}
\begin{threeparttable}
\begin{tabular}{lcccc}
\toprule
Specification & $\hat\beta$ & SE & Wild $p$ & Pre / post models \\
\midrule
\multicolumn{5}{l}{\emph{A. 2024-06-24: GPQA and MATH enter the Quality Index (controls MMLU, HumanEval)}} \\
Baseline & $0.762^{***}$ & $(0.253)$ & 0.003 & 33 / 59 \\
Four-parameter logistic ability model & $0.688^{*}$ & $(0.335)$ & 0.051 & 33 / 59 \\
Non-reasoning models only & $0.759^{***}$ & $(0.265)$ & 0.004 & 33 / 51 \\
Arena rating as a third control & $0.557$ & $(0.284)$ & 0.103 & 29 / 25 \\
\midrule
\multicolumn{5}{l}{\emph{B. 2025-02-16: five benchmarks enter Intelligence Index v1 (controls GPQA, MATH-500)}} \\
Baseline & $-0.324^{**}$ & $(0.142)$ & 0.015 & 61 / 97 \\
Four-parameter logistic ability model & $-0.250$ & $(0.171)$ & 0.168 & 61 / 97 \\
Non-reasoning models only & $-0.415^{**}$ & $(0.151)$ & 0.021 & 48 / 57 \\
Without HLE (public three weeks) & $-0.556^{***}$ & $(0.151)$ & 0.003 & 61 / 97 \\
Newly indexed minus removed HumanEval & $0.287$ & $(0.208)$ & 0.233 & 61 / 97 \\
\quad same, ability model & $-0.019$ & $(0.169)$ & 0.923 & 61 / 97 \\
\midrule
\multicolumn{5}{l}{\emph{C. Removal at v1: HumanEval, still scored by AA, vs.\ GPQA and MATH-500}} \\
Baseline & $-0.611^{**}$ & $(0.235)$ & 0.043 & 60 / 73 \\
Four-parameter logistic ability model & $-0.071$ & $(0.126)$ & 0.578 & 60 / 73 \\
\midrule
\multicolumn{5}{l}{\emph{D. Pooled}} \\
Six inclusion events & $0.312^{***}$ & $(0.069)$ & 0.001 & 411 / 547 \\
Four main events, non-reasoning models only & $0.127$ & $(0.097)$ & 0.225 & 132 / 124 \\
\bottomrule
\end{tabular}
\begin{tablenotes}\footnotesize
\item \emph{Notes:} Same estimator as Table~\ref{tab:did}; one scoring vintage per benchmark. Panel A: window 2023-06-24 to 2025-02-16. Panels B and C: window 2024-06-24 to 2025-08-05. ``Newly indexed minus removed'' residualises both on GPQA and MATH-500 and compares them directly, so trends specific to the controls cancel. Wild-cluster-bootstrap $p$-values with 1,999 replications. MMLU, also removed at v1, has too few post-removal scores. \sym{*} $p<0.1$, \sym{**} $p<0.05$, \sym{***} $p<0.01$.
\end{tablenotes}
\end{threeparttable}
\end{table}

\begin{table}[t]\centering\small
\caption{Benchmark age, seasoned controls and a balanced event study}\label{tab:age}
\begin{threeparttable}
\begin{tabular}{lccc}
\toprule
Specification & $\hat\beta$ & SE & Wild $p$ \\
\midrule
\multicolumn{4}{l}{\emph{A. Age of the benchmark at inclusion}} \\
Six events: public $<6$ months & $0.409^{***}$ & $(0.071)$ & 0.000 \\
Six events: additional effect if public $\ge 6$ months & $-0.698^{***}$ & $(0.125)$ & 0.000 \\
Six events: per log(1 + months public) & $-0.187^{**}$ & $(0.054)$ & 0.011 \\
Without v1: public $<6$ months & $0.378^{***}$ & $(0.079)$ & 0.000 \\
Without v1: additional effect if public $\ge 6$ months & $0.384$ & $(0.280)$ & 0.262 \\
\midrule
\multicolumn{4}{l}{\emph{B. Controls indexed for at least six months}} \\
Main estimate & $0.424^{***}$ & $(0.077)$ & 0.000 \\
January 2026 stack, original controls & $0.180$ & $(0.153)$ &  \\
January 2026 stack, seasoned controls & $0.323$ & $(0.102)$ &  \\
June 2026 stack, original controls & $0.761$ & $(0.166)$ &  \\
June 2026 stack, seasoned controls & $0.721$ & $(0.161)$ &  \\
\midrule
\multicolumn{4}{l}{\emph{C. Event study on the three stacks that span all bins (reference: months $-2$ to $0$)}} \\
Months -6 to -4 & $-0.026$ & $(0.110)$ & \\
Months -4 to -2 & $-0.051$ & $(0.121)$ & \\
Months 0 to 2 & $0.173$ & $(0.170)$ & \\
Months 2 to 4 & $0.292$ & $(0.177)$ & \\
Months 4 to 6 & $0.603$ & $(0.209)$ & \\
\bottomrule
\end{tabular}
\begin{tablenotes}\footnotesize
\item \emph{Notes:} Panel A: months between a benchmark's publication (first archived display for AA-built benchmarks) and its inclusion; six events pool the four main and two early revisions, ``without v1'' drops the February 2025 revision. Panel B: controls in the January 2026 stack restricted to GPQA, HLE and SciCode, and in the June 2026 stack to HLE, SciCode and AA-LCR. Panel C: the 2025-08-05, 2025-09-04 and 2026-01-07 stacks, which have models in every bin. \sym{*} $p<0.1$, \sym{**} $p<0.05$, \sym{***} $p<0.01$.
\end{tablenotes}
\end{threeparttable}
\end{table}

\FloatBarrier
\section{Heterogeneity}\label{app:het}
The effect is smaller for the three AA-built benchmarks, which AA partly keeps private (0.26, SE 0.10), than for the seven external benchmarks (0.42, SE 0.08). This is consistent with privacy limiting targeting, but the difference is not significant. It is larger for agentic benchmarks (0.44 against 0.30), whose scaffolds and tool protocols are cheap to target, and for proprietary than open-weights models (0.45 against 0.30). It is present for the ten largest labs (0.31) and for the other 44 developers (0.48). It is concentrated among reasoning models (Section~\ref{sec:reason}).

\begin{table}[!htbp]\centering\small
\caption{AA's scoring of the same models over time}\label{tab:drift}
\begin{threeparttable}
\begin{tabular}{lccc}
\toprule
 & Benchmark-events & Models & Model-specific revisions \\
\midrule
\multicolumn{4}{l}{\emph{A. Share of models whose score was revised other than in a batch re-scoring}} \\
Newly indexed benchmarks, pre-event models & 10 & 1766 & 0.212 \\
Newly indexed benchmarks, post-event models & 10 & 2700 & 0.175 \\
Control benchmarks, pre-event models & 22 & 6635 & 0.071 \\
Control benchmarks, post-event models & 22 & 5863 & 0.136 \\
\midrule
\multicolumn{4}{l}{\emph{B. Main estimate (linear first stage)}} \\
One reference vintage per benchmark (baseline) & \multicolumn{3}{c}{$0.378$ $(0.079)$, wild $p<0.001$} \\
First published score of each model & \multicolumn{3}{c}{$0.369$ $(0.058)$, wild $p<0.001$} \\
\bottomrule
\end{tabular}
\begin{tablenotes}\footnotesize
\item \emph{Notes:} Four main stacks. Each model's published score on each benchmark is followed across snapshots from the event onward. A batch re-scoring is a snapshot date on which at least half of the scored models change; other changes are model-specific. Panel B re-estimates the main design with each model's first published score on every benchmark instead of a single reference vintage per benchmark; wild-cluster-bootstrap $p$-values.
\end{tablenotes}
\end{threeparttable}
\end{table}

\begin{table}[!htbp]\centering\small
\caption{Test-time compute and same-domain controls}\label{tab:compute}
\begin{minipage}{\linewidth}
\centerline{\begin{tabular}{lcccc}
\toprule
 & Linear & Same capability & Models (lin.) & Post models (lin.) \\
\midrule
A. Models with tokens per task: no control & $1.18$ $(0.37)$ [0.057] & $0.87$ $(0.33)$ [0.060] & 40 & 40 \\
\quad + log tokens, $\times$ treated, $\times$ post & $1.15$ $(0.42)$ [0.045] & $0.78$ $(0.31)$ [0.045] & 40 & 40 \\
\quad coefficient on treated $\times$ log tokens & $0.21$ $(0.14)$ & $0.20$ $(0.06)$ & & \\
B. Controls from the same domain class only & $0.43$ $(0.10)$ [$<$0.001] & $0.39$ $(0.08)$ [$<$0.001] & 506 & 392 \\
\bottomrule
\end{tabular}}
\par\smallskip\footnotesize\emph{Notes:} Four main stacks. Panel A: models with AA's cost of running the index per task (October--November 2026 snapshots); tokens per task approximated by cost per task divided by the output price per token; log tokens enter on their own, interacted with treated and interacted with post. Panel B: controls restricted to the stack's benchmarks of the same domain class as the treated benchmark (reasoning; coding and agentic; knowledge and instruction following), with stack $\times$ domain $\times$ post effects. In Panel A every model is post-event in at least one revision and 11 are also pre-event in a later revision; identification comes almost entirely from the June 2026 revision (9 pre-event and 29 post-event models). Standard errors clustered by developer; wild-cluster-bootstrap $p$-values in brackets.
\end{minipage}
\end{table}

\FloatBarrier
\section{AA re-scorings and OpenRouter usage}\label{app:rescore}
This appendix summarises a separate analysis of the same archives. When AA changes its methodology, it re-scores all models at once, which changes the ranks displayed on the leaderboard without changing the models. For the three re-scorings with complete OpenRouter coverage (2025-08-05, 2025-09-04 and 2026-01-07; 248 model-events, 111 model families), we regress the change in a family's log weekly token volume---the mean of weeks 1--4 after the re-scoring minus the mean of weeks $-4$ to $-1$---on its log rank improvement, with event fixed effects and clustering by family. The coefficient is 0.12 (SE 0.26). A one-SD rank improvement changes usage by $+2.7\%$ (95\% interval $-9\%$ to $+14\%$), so effects larger than about 15\% are ruled out. Pre-event coefficients are jointly insignificant ($p=0.19$), and pooled placebo dates give no effect, although one of the three individual placebo dates (ten weeks early) is significant, a reminder that weekly usage is noisy. Displayed AA scores therefore do not move OpenRouter demand quickly. This supports reading the usage regressions in Appendix~\ref{sec:value} as reflecting model attributes rather than the displayed scores.

\FloatBarrier
\section{AA sub-indices}\label{app:subindex}
AA also publishes Coding, Math and Agentic indices. Regressing each on the component scores, as for the main index, recovers their compositions ($R^2$ above 0.999 in clean snapshots). The Coding Index combined LiveCodeBench and SciCode from February 2025, added Terminal-Bench Hard on 2025-10-03 (1/3 each), became SciCode (1/3) and Terminal-Bench Hard (2/3) on 2026-01-07, and SciCode and Terminal-Bench 2.1 in June 2026. The Math Index combined AIME 2024 and MATH-500 and became AIME 2025 alone on 2025-09-15. The Agentic Index first appears on 2025-10-03 with $\tau^2$-Bench and Terminal-Bench Hard at 1/2 each; from January 2026 it combines GDPval-AA (2/3) and $\tau^2$-Bench (1/3), and from June 2026 GDPval-AA and $\tau^3$-Banking. Every change falls on the date of a main-index revision or within six weeks after it, so the sub-indices do not provide timing separate from the main index; a design that exploits different inclusion dates across indices needs third-party indices. For the three benchmarks that entered a sub-index weeks after the main index, scores do not rise further after the sub-index date ($-0.16$, SE 0.19; Table~\ref{tab:dose}, Panel B), relative to IFBench and AA-LCR, which entered no sub-index. A second, more prominent display therefore adds nothing detectable, in line with the display-only evaluations of Section~\ref{sec:mech}.

\FloatBarrier
\section{Developers' launch materials}\label{app:launch}
\paragraph{Open-weights developers.} For 39 developers that release open-weights models on Hugging Face (42 organisation accounts, among them Alibaba/Qwen, DeepSeek, Meta, Mistral, Google's Gemma, Microsoft, NVIDIA, Moonshot, Zhipu, MiniMax, IBM and AI2), we list all model repositories through the Hugging Face API, drop quantised, converted and adapter copies, and retrieve each repository's model card as it stood seven days after the repository was created, from the commit history. Later edits, which often add benchmark tables months after release, are therefore excluded. Of 2,779 repositories, 616 contain a benchmark table at release; matched to AA base models and de-duplicated by release, they give 473 releases. Seventeen small organisation accounts returned no repositories because the Hugging Face API became unreachable during collection, so the panel does not cover their releases.

\begin{table}[tbp]\centering\small
\caption{Developers' launch materials: citations of AA, reporting and salience}\label{tab:launch}
\begin{minipage}{\linewidth}
\centerline{\begin{tabular}{lcc}
\toprule
 & Estimate & SE / note \\
\midrule
\multicolumn{3}{l}{\emph{A. Share of releases whose launch material cites Artificial Analysis}} \\
2024H1 & 0.000 & 45 releases \\
2024H2 & 0.000 & 70 releases \\
2025H1 & 0.008 & 133 releases \\
2025H2 & 0.079 & 139 releases \\
2026H1 & 0.115 & 96 releases \\
2026H2 & 0.316 & 95 releases \\
\midrule
\multicolumn{3}{l}{\emph{B. Developers' reporting of a benchmark after AA indexes it (linear probability)}} \\
After inclusion (release, benchmark, age-bin effects) & $0.056$ & $(0.041)$ \\
After inclusion (benchmark-specific age profiles) & $0.022$ & $(0.035)$ \\
\quad 0--3 months after inclusion & $0.026$ & $(0.037)$ \\
\quad 3--6 months after inclusion & $0.105^{**}$ & $(0.048)$ \\
\quad 6--12 months after inclusion & $0.065$ & $(0.054)$ \\
\midrule
\multicolumn{3}{l}{\emph{C. AA excess score around a lab's first report of a benchmark (ref.: 3 months before)}} \\
More than 6 months before & $-0.17$ & $(0.18)$ \\
3--6 months before & $-0.28^{*}$ & $(0.15)$ \\
The release that first reports it & $0.33^{***}$ & $(0.12)$ \\
0--3 months after & $0.23$ & $(0.16)$ \\
3--6 months after & $0.07$ & $(0.25)$ \\
More than 6 months after & $-0.24$ & $(0.28)$ \\
\midrule
\multicolumn{3}{l}{\emph{D. Developers that had cited AA before the event (base-model level)}} \\
AA inclusion: additional effect for these developers & $0.01$ & $(0.22)$; wild $p$ 0.98 \\
Placebo: additional rise for these developers & $1.03^{***}$ & $(0.35)$; wild $p$ 0.02 \\
Other developers: inclusion minus placebo & $0.30$ & $(0.19)$; wild $p$ 0.19 \\
\bottomrule
\end{tabular}}
\par\smallskip\footnotesize\emph{Notes:} Launch materials for 578 releases (Appendix~\ref{app:launch}). Panel A: share of releases whose launch material mentions Artificial Analysis. Panel B: linear probability that a release reports a benchmark, release $\times$ benchmark panel of AA-indexed and comparison benchmarks; release, benchmark and benchmark-age-bin effects (second row: benchmark-specific age profiles); standard errors are clustered by developer. Panel C: AA excess score of a developer's models relative to the release in which the developer first reports the benchmark, reference three months before. Panel D: triple difference at the base-model level; ``salience'' = the developer's launch materials cited AA before the event; the last row compares AA inclusion with the Vals placebo for the other developers. Wild-cluster-bootstrap $p$-values with 1,999 replications. \sym{*} $p<0.1$, \sym{**} $p<0.05$, \sym{***} $p<0.01$.
\end{minipage}
\end{table}

\begin{table}[tbp]\centering\small
\caption{Placebo benchmarks by age: coverage}\label{tab:placebocov}
\begin{minipage}{\linewidth}
\resizebox{\linewidth}{!}{\begin{tabular}{llrrrrcccc}
\toprule
Months & Placebo sample & Benchmarks & Developers & Models & Post models & Reasoning & Coding/agentic & Knowledge & Professional \\
\midrule
1 & All never-indexed & 9 & 50 & 211 & 109 & 2 & 2 & 0 & 5 \\
1 & Never named & 6 & 50 & 211 & 109 & 2 & 1 & 0 & 3 \\
2 & All never-indexed & 9 & 41 & 150 & 48 & 2 & 4 & 0 & 3 \\
2 & Never named & 6 & 40 & 143 & 31 & 2 & 2 & 0 & 2 \\
3 & All never-indexed & 2 & 48 & 193 & 73 & 1 & 0 & 0 & 1 \\
4 & All never-indexed & 3 & 52 & 244 & 148 & 1 & 0 & 0 & 2 \\
4 & Never named & 2 & 52 & 244 & 148 & 0 & 0 & 0 & 2 \\
6 & All never-indexed & 8 & 50 & 218 & 109 & 2 & 1 & 1 & 4 \\
6 & Never named & 6 & 50 & 218 & 109 & 1 & 1 & 0 & 4 \\
9 & All never-indexed & 3 & 44 & 169 & 56 & 0 & 0 & 1 & 2 \\
9 & Never named & 2 & 43 & 157 & 50 & 0 & 0 & 0 & 2 \\
12 & All never-indexed & 1 & 47 & 204 & 109 & 0 & 1 & 0 & 0 \\
12 & Never named & 1 & 47 & 204 & 109 & 0 & 1 & 0 & 0 \\
\bottomrule
\end{tabular}}
\par\smallskip\footnotesize\emph{Notes:} Young benchmarks that no AA index rewards (Vals.ai, Epoch AI, AA-displayed), with a placebo event at the given number of months after launch and at least 15 pre-event and 8 post-event models. Never named: no developer had reported the benchmark in launch materials before the placebo event. Domain classes from benchmark names; professional = law, finance, tax and medicine.
\end{minipage}
\end{table}

\paragraph{Closed-lab developers.} For OpenAI, Anthropic, Google, xAI and Amazon, we collect the official announcement and model card or system card of each model release (73, 43, 56, 27 and 15 documents), from the developers' sites and the Internet Archive, and record the benchmarks each reports. The main specification uses announcements and model cards (105 releases).

\paragraph{Benchmark names.} A dictionary of regular expressions maps benchmark names and their common variants (for example ``$\tau^2$-Bench'', ``tau2-bench'' and ``Tau2'') to the AA benchmarks, to the never-indexed placebo benchmarks and to Artificial Analysis itself. A benchmark counts as named before an event if any release before the event reports it; an AA benchmark counts as named before inclusion if at least two developers had reported it. AA-LCR, whose abbreviation also denotes unrelated long-context tests, is treated as not named. Including developer documentation and third-party pages for the closed labs raises the citation share slightly (to 10\% in the second half of 2025 and 33\% in the second half of 2026) and leaves the reporting estimates unchanged (5.8 points, SE 4.0).

\subsection{Rank, public training data, citations of the index and reporting}\label{app:launchres}
\paragraph{Rank.} By index rank when a model first appears, the excess score is 0.27 for models ranked below 20th, 0.30 higher for ranks 4--20 and 0.75 higher for the top three (Table~\ref{tab:structure}, Panel C). The response rises monotonically with rank rather than peaking near a threshold. Either the return to the index is largest for developers competing for the top, or the first stage fits worst for the strongest models.

\paragraph{Targeting effort in public data.} Public training datasets that refer to a newly indexed benchmark do not increase after inclusion once time since publication is allowed for (Appendix Table~\ref{tab:hf}).

\paragraph{Developers cite the index.} The share of releases whose launch material cites Artificial Analysis was zero in 2024, 0.8\% in the first half of 2025, 7.9\% in the second half, 11.5\% in the first half of 2026 and 31.6\% in the second (Table~\ref{tab:launch}, Panel A; Figure~\ref{fig:launch}, Panel A). Over the period of the main events, the index became something developers quote to buyers.

\paragraph{Reporting and selective disclosure.} Inclusion changes developers' own reporting only modestly. In a release $\times$ benchmark panel with release, benchmark and benchmark-age effects, the probability that a release reports a benchmark rises by 5.6 percentage points after AA indexes it (SE 4.1), peaking at 10.5 points three to six months after inclusion (SE 4.8), and by 2.2 points with benchmark-specific age profiles (Panel B). Developers' first reports of a benchmark are informative about timing in another way. Around the release in which a developer first reports a benchmark, its AA excess score dips three to six months earlier ($-0.28$), peaks at the reporting release ($+0.33$, SE 0.12) and fades afterwards ($+0.23$, $+0.07$, $-0.24$; Panel C). Developers report a benchmark when they do well on it. This is selective disclosure; it is not evidence that reporting precedes targeted effort, so adoption dates cannot serve as a second treatment.

\paragraph{Salience.} If inclusion works through the index, it might be stronger among developers that cite AA. It is not: among developers that had cited AA before the event, the additional inclusion effect is 0.01 (SE 0.22; wild $p=0.98$; Panel D). The placebo, by contrast, rises by 1.03 more among these developers (wild $p=0.02$). They are mostly frontier labs, which also report and push young benchmarks of their own, consistent with the attention reading of the learning curves. Among the other developers, the inclusion effect exceeds the placebo by 0.30 (SE 0.19; wild $p=0.19$), but that placebo rests on 39 models from 11 developers.

\end{document}